\documentclass[fleqn,usenatbib]{mnras}
\hypersetup{hypertexnames=false}
\usepackage{newtxtext,newtxmath}
\usepackage{graphicx}
\usepackage{booktabs}
\usepackage{amsmath}
\usepackage{bm}
\usepackage{tikz}
\usepackage{physics}
\usepackage{orcidlink}   
\usepackage{fontawesome5}
\usepackage[nolist]{acronym}
\newcommand{\scriptrepo}{https://github.com/chzruan/haloemu/blob/main/}
\newcommand{\plotscript}[1]{\href{\scriptrepo#1}{\faGithub}}
\usetikzlibrary{arrows.meta,positioning,fit,backgrounds}

\newcommand{\Mpch}{\,h^{-1}\,\mathrm{Mpc}}
\newcommand{\hMsun}{\,h^{-1}\mathrm{M}_\odot}
\newcommand{\xmm}{\xi_{\rm mm}}
\newcommand{\xhh}{\xi_{\rm hh}}

\newcommand{\pkmm}{P_{\rm mm}}
\newcommand{\thetavec}{\boldsymbol{\theta}}
\newcommand{\fR}{f(R)}
\newcommand{\fRz}{\log_{10}|f_{R0}|}
\newcommand{\hMpc}{\,h\,{\rm Mpc}^{-1}}
\newcommand{\Gpch}{\,(h^{-1}\,\mathrm{Gpc})^{3}}

\newacro{BAO}{baryonic acoustic oscillations}
\newacro{CMB}{cosmic microwave background}
\newacro{DE}{dark energy}
\newacro{DM}{dark matter}
\newacro{DoF}{degree of freedom}
\newacro{GP}{Gaussian process} 
\newacro{GR}{general relativity}
\newacro{HMF}{halo mass function}
\newacro{HOD}{halo occupation distribution}
\newacro{HS}{Hu-Sawicki}
\newacro{HSM}{halo streaming model}
\newacro{IC}{initial conditions}
\newacro{LOO}{leave-one-out}
\newacro{LPT}{Lagrangian perturbation theory}
\newacro{LSS}{large-scale structure}
\newacro{MG}{modified gravity}
\newacro{PC}{principal component}
\newacro{PCA}{principal component analysis}
\newacro{PM}{particle mesh}
\newacro{RMS}{root-mean-squared}
\newacro{SEM}{standard error of the mean}
\newacro{SV}{sample variance}

\title[Halo statistics in $f(R)$ gravity]
{The halo streaming model in $f(R)$ gravity -- I. Matter, halo and galaxy clustering}

\author[C.-Z. Ruan and B. Li]{
Cheng-Zong Ruan\,\orcidlink{0000-0001-7255-0536}$^{1}$\thanks{E-mail: cheng-zong.ruan@durham.ac.uk} and
Baojiu Li\,\orcidlink{0000-0002-1098-9188}$^{1,2}$\thanks{E-mail: baojiu.li@durham.ac.uk}
\\
$^{1}$Institute for Computational Cosmology, Department of Physics, Durham University, South Road, Durham DH1 3LE, UK\\
$^{2}$National Astronomical Observatories, Chinese Academy of Sciences, Datun Road, Beijing 100101, China\\
}

\date{Accepted XXX. Received YYY; in original form \today}
\pubyear{2027}

\begin{document}
\label{firstpage}
\pagerange{\pageref{firstpage}--\pageref{lastpage}}
\maketitle

\begin{abstract}
This is the first of two papers that build a complete halo streaming model of galaxy clustering in Hu--Sawicki $\fR$ gravity using ingredients emulated from $N$-body simulations. We present \textsc{haloemu}, Gaussian-process emulators of the matter power spectrum, halo mass function and halo correlation functions as functions of $(\Omega_{\rm m0}, h, n_{\rm s}, S_8, \fRz)$; a companion paper will present the emulators of pairwise velocities. The emulators are trained on the 64 \textsc{DEGRACE}-pilot cosmologies, each run as five $\fR$ and $\Lambda$CDM pairs with matched initial conditions in a $1024\Mpch$ box. By emulating the ratios of statistics to the $\Lambda$CDM counterpart, in which sample variance largely cancels, and then multiplying by a $\Lambda$CDM emulator, we achieve $0.5\%$--$0.6\%$ accuracies for the matter power spectrum and halo mass function. 
For halo correlation functions, we use one-loop Lagrangian perturbation theory with one emulated linear bias per halo sample for scales above $50\Mpch$, and an emulated smooth correction to extend that down to $0.5\Mpch$. The emulator prediction has a median accuracy of $0.3\%$ in $\Lambda$CDM and $0.8\%$--$1.0\%$ in $\fR$ gravity, for pairs of halo samples in the separate range $0.5$--$120\Mpch$. Combining these with the velocity emulators from Paper~II, the halo streaming model is found to faithfully recover the truth parameter values of $\fR$ gravity using galaxy clustering data, when applied to Stage-IV-like mock galaxy catalogues. \textsc{haloemu} is available on \href{https://github.com/chzruan/haloemu}{GitHub}.
\end{abstract}


\section{Introduction}
\label{sec:intro}

Current generation of \ac{LSS} surveys, such as the Dark Energy Spectroscopic Instrument \citep[DESI;][]{DESI:2016arXiv161100036D} and the \textit{Euclid} mission
\citep{Euclid:2011arXiv1110.3193L,Euclid:2025A&A...697A...1E.Overview} --- are mapping the cosmic web with unprecedented statistical power. This makes them ideal tools for the tests of the laws of fundamental physics, such as the nature of \ac{DM}, the origin of \ac{DE} and accelerated cosmic expansion, and the behaviour of gravity on cosmological scales \citep[e.g.][]{Zhang:2007PhRvL..99n1302Z,Hu:2013PhRvD..88l3514H,Zhang:2026RAA....26h4006Z}. DESI's recent measurements of \ac{BAO}, combined with the \ac{CMB} and type Ia supernovae, already hint at a departure from a cosmological constant \citep[e.g.][]{Wang:2024MNRAS.534.3869W,DESI:2025PhRvD.112h3515A,DESI:2025JCAP...02..021A,Ye:2025PhRvL.134r1002Y}, $\Lambda$, which has so far withstood various tests as the standard model of \ac{DE} \citep[see, however, e.g.][]{Efstathiou:2026arXiv261137391E}.

Among the simplest and most studied alternatives to \ac{GR} with a cosmological constant as an explanation for \ac{DE} is $\fR$ gravity \citep{Sotiriou:2010RvMP...82..451S,DeFelice:2010LRR....13....3D}, a theory of \ac{MG} where the standard Einstein--Hilbert action is supplemented by a function of the Ricci scalar. Its \citet[\acs{HS};][]{Hu:2007PhRvD..76f4004H}\acused{HS} variant reproduces a $\Lambda$CDM expansion history while modifying structure growth through a scalar fifth force, and recovers GR in dense regions through the chameleon screening mechanism \citep{Khoury:2004PhRvD..69d4026K,Khoury:2004PhRvL..93q1104K,Zhang:2007PhRvD..76b4007Z,Li:2012MNRAS.421.1431L}. The single free parameter of this model, $f_{R0}$, sets the present-day amplitude of the scalar field and therefore the range of the fifth force, and has been constrained with cosmological data in a number of studies
\citep[e.g.][]{Zhang:2006PhRvD..73l3504Z,Dossett:2014JCAP...03..046D,Hu:2016MNRAS.459.3880H,Liu:2016PhRvL.117e1101L,He:2018NatAs...2..967H}. Probing its transition from the unscreened to the screened, GR, regime is a central goal of forthcoming surveys
\citep{Koyama:2016RPPh...79d6902K,Ferreira:2019xrr,Viglione:2026PhRvD.113l4017V}.

Extracting that signal requires theoretical predictions matched to the sub-percent precision of the data deep in the nonlinear regime, where screening operates and perturbation theory breaks down. The chameleon mechanism depends on the local density and potential, so that only full $N$-body simulations can capture its behaviour at halo scale reliably \citetext{e.g.\ \citealt{Oyaizu:2008PhRvD..78l3523O,Li:2011_ECOSMOG_code_paper,Puchwein:2013MNRAS.436..348P}; \mbox{\citealt{Arnold:2019NatAs...3..945A}}}. Running them inside a likelihood analysis is not feasible due to their strong computational cost, which has motivated faster approximate simulations of \ac{MG}, such as the COLA method \citep{Winther:2017JCAP...08..006W.MGCOLA,Fiorini:2021JCAP...09..021F.COLA,Song:2024JCAP...07..093S,Hoyland:2025MNRAS.541.3167H}, and emulators for \ac{MG} trained using simulations \citep{Saadeh:2025MNRAS.537..448S,Orjuela-Quintana:2026PhRvD.114l3520O}, such as the matter power spectrum emulators of \citet{Winther:2019PhRvD.100l3540W,Fremstad:2025A&A...702A.120F},
\textsc{forge} \citep{Arnold:2022MNRAS.515.4161A.FORGE_1}, \textsc{e-mantis} \citep{2024MNRAS.527.7242S.e-MANTIS}, and the nonlinear reaction approach \citep[e.g.][]{Cataneo:2019MNRAS.488.2121C}. These methods target the matter field and quote few-per-cent accuracy on the nonlinear $P(k)$ boost.

The main aim of this work is a model of the full shape of the redshift-space galaxy clustering in modified gravity. In the streaming model \citep{Fisher:1995ApJ...448..494F,Sheth:2001MNRAS.326..463S,Scoccimarro:2004PhRvD..70h3007S.RSD,Reid:2011MNRAS.417.1913R,Kuruvilla:2018MNRAS.479.2256K,Cuesta-Lazaro:2020MNRAS.498.1175C,Chen:2021RAA....21..176C,Hang:2022MNRAS.517..374H,Pugno:2025JCAP...01..075P}, the redshift-space correlation function is the real-space one formally convolved with the distribution of the pairwise line-of-sight velocities.
The \acl{HSM} \citep[\acs{HSM},][]{Ruan:2026MNRAS.553g1842R.HSM}\acused{HSM} applies it to haloes and adds the halo-model decomposition into central and satellite galaxies \citep[e.g.][]{Yang:2003MNRAS.339.1057Y,Zheng:2004id}, so that the anisotropic clustering of galaxies follows, down to nonlinear scales, from three halo ingredients: the mass function, the real-space correlation function and the moments of the pairwise velocity distribution function.
It builds the anisotropic clustering of galaxies from these ingredients \citep[e.g.][]{Tinker:2007MNRAS.374..477T,Miyatake:2022PhRvD.106h3519M,Cuesta-Lazaro:2023MNRAS.523.3219C}, rather than emulating the observable directly \citep[e.g.][]{Zhai:2019ApJ...874...95Z,Zhai:2023ApJ...948...99Z,Wang_2024,Wang:2025ApJ...994...51W,Paillas:2024MNRAS.531..898P,Cuesta-Lazaro:2024MNRAS.531.3336C}, down to the small scales on which the fifth force acts on the velocities of haloes \citep[e.g.][]{Ruan:2022MNRAS.514..440R}.

This paper presents \textsc{haloemu}\footnote{\url{https://github.com/chzruan/haloemu}}, a \ac{GP} emulator suite for halo statistics in $\fR$ gravity, following the principal idea of simulation-trained cosmological emulators \citep[e.g.][]{Heitmann:2009ApJ...705..156H,Nishimichi:2019ApJ...884...29N,DeRose:2019ApJ...875...69D.AemulusI,McClintock:2019ApJ...872...53M.AemulusHMF,Zhai:2019ApJ...874...95Z,2024A&A...691A.323S.e-MANTIS,Shen:2025JCAP...03..056S,Chen:2025SCPMA..6889512C,Gan:2026RAA....26h5007G,Lovell:2026MNRAS.552g1860L}.
It is the first of two papers to provide these ingredients for Hu-Sawicki $\fR$ gravity with $n=1$, and in $\Lambda$CDM, as functions of $(\Omega_{\rm m0}, h, n_{\rm s}, S_8)$ and $\fRz\in[-7,-4]$. Here we emulate the halo mass function over $10^{12.5}$--$10^{14.7}\hMsun$ and the real-space correlation functions of halo samples at $0.5$--$120\Mpch$, together with the matter power spectrum up to $k=6\hMpc$. The moments of the halo pairwise velocity are presented in Paper~II (Ruan et al., in preparation).

The defining feature of the training simulations is that the $\fR$ and $\Lambda$CDM runs are seed-paired: for every training cosmology, the \ac{MG} simulation starts from the \ac{IC} of its $\Lambda$CDM counterpart. The ratio of any statistic between the two models, taken realisation by realisation, substantially cancels the shared sample variance and isolates the \ac{MG} \textit{response}. We show that emulating this seed-paired boost, and multiplying it into a $\Lambda$CDM emulator of the same statistic, is necessary for us to approach $\Lambda$CDM accuracy for the mass function and the matter clustering. The simulations expose, by comparing with a suite of 100 realisations at a fiducial cosmology, a systematic offset caused by the re-use of initial conditions across the (small number of) training cosmologies, which an internal cross-validation fails to detect. We investigate a method to largely remove this systematic offset.

For halo clustering, we find that it is better to select samples with fixed number density rather than fixed cutoff halo mass, so that the counting noise is comparable across cosmologies, following the \textsc{Dark Quest} project \citep{Nishimichi:2019ApJ...884...29N,Kobayashi:2020PhRvD.102f3504K}. 
We use one-loop Lagrangian perturbation theory, with one emulated linear bias per halo sample, to describe their correlation functions above $50\Mpch$. 
This is then extended to smaller halo separations using a smooth correction emulated for every pair of halo samples.
In $\fR$ gravity, the linear bias and correction are again boosts relative to their $\Lambda$CDM counterparts from the same \ac{IC}. 
As a first test of the emulators, we combine them into the \ac{HSM}, together with the velocity moments of Paper~II, and recover $\fRz$ from the redshift-space multipoles of mock galaxy catalogues. 
The application to the measurements of DESI and \textit{Euclid} is left to future work.

The paper is organised as follows.
Section~\ref{sec:sim} describes the simulations used in this work, and Appendix~\ref{sec:noise} explains the method to remove from the training data the offset imprinted by the common \ac{IC}s in the $\fR$ gravity and its $\Lambda${\rm CDM} counterpart runs. 
Section~\ref{sec:framework} presents the Gaussian-process framework and the validation strategy, and introduces the seed-paired boost (Section~\ref{sec:boost}).
Sections~\ref{sec:matter}--\ref{sec:xihh} present the emulated properties: the matter power spectrum, the halo mass function and the halo--halo correlation function at fixed number density; Section~\ref{sec:vel} refers to Paper~II for the emulators of the pairwise velocity moments.
Section~\ref{sec:recovery} puts the emulators together into the \ac{HSM} pipeline, to recover $\fRz$ from the redshift-space clustering of mock galaxies. 
We conclude in Section~\ref{sec:conclusion}.

We adopt the usual notations in cosmology, with $\Omega_{\rm m0}$ and $\Omega_{\rm b0}$ denoting respectively the present-day density parameters of matter and baryons, $h\equiv H_0/\left(100\,\textrm{km}\,\textrm{s}^{-1}\textrm{Mpc}^{-1}\right)$,  $n_{\textrm{s}}$ the power index of the primordial spectrum, $S_8\equiv\sigma_8/\sqrt{\Omega_{\rm m0}/0.3}$ with $\sigma_8$ the \ac{RMS} matter density fluctuation at $8\,h^{-1}\textrm{Mpc}$ smoothing, and $\sum m_\nu$ the sum of neutrino masses. 
$f_{R0}$ is the background value of the scalar \ac{DoF} in $\fR$ gravity at today. 
For $n=1$, it is the single parameter which controls the effects of \ac{MG} in the \ac{HS} model. 
In the interest of space, we will not describe $\fR$ gravity in this paper, as useful references are plenty \citep[e.g.][]{Sotiriou:2010RvMP...82..451S,Hu:2007PhRvD..76f4004H}. 
It suffices to mention that a larger $|f_{R0}|$ means larger deviations from \ac{GR}.

\section{Simulations}
\label{sec:sim}

The training data are the \textsc{DEGRACE}\footnote{Dark Energy, GRavity and the Accelerated Cosmic Expansion.}-pilot simulations \citep{Ruan:2026MNRAS.553g1842R.HSM}.
The $\Lambda$CDM part comprises $N_{\rm model}=64$ cosmologies drawn from a Sobol sequence in
\begin{equation}
  \thetavec_4 = (\Omega_{\rm m0},\, h,\, n_{\rm s},\, S_8),
\end{equation}
over $\Omega_{\rm m0}\in[0.15,0.45]$, $h\in[0.60,0.80]$, $S_8\in[0.65,0.95]$ and $n_{\rm s}\in[0.94,0.99]$, with $\Omega_{\rm b}h^2=0.0224$ and $\sum m_\nu=0.06\,$eV fixed, and the universe assumed to be flat. 
Each cosmology is simulated with five independent realisations of \ac{IC} using $1024\Mpch$ boxes. 
The $\fR$ gravity part repeats the same 64 background cosmologies with a fifth parameter, \begin{equation}
  \thetavec_5 = (\Omega_{\rm m0},\, h,\, n_{\rm s},\, S_8,\, \fRz),
  \quad \fRz \in [-7,-4].
\end{equation}
Every $\fR$ run starts from the same \ac{IC} as its $\Lambda$CDM counterpart, so that the two differ only in the gravity solver. $\fR$ gravity's effect on the background expansion history is negligible.

\begin{figure}
  \includegraphics[width=\columnwidth]{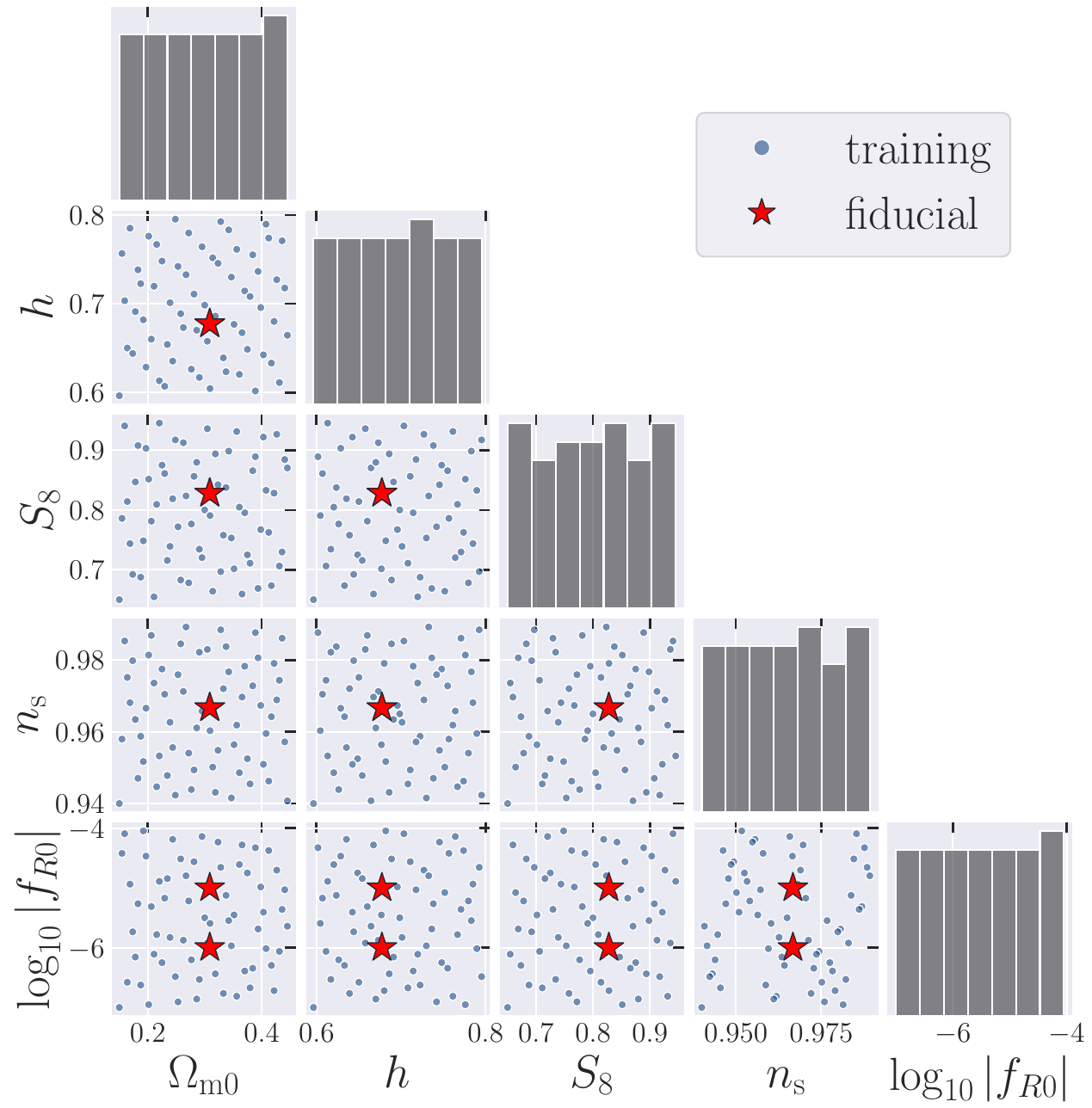}
  \caption{
  Cosmological parameters of the \textsc{DEGRACE}-pilot $f(R)$ simulations, sampled in the parameter space $(\Omega_{\rm m0},\,h,\,S_8,\,n_{\rm s},\,\log_{10}|f_{R0}|)$. 
  Blue points show the 64 training cosmologies, drawn from a Sobol sequence. Red stars mark the F5 and F6 fiducial cosmologies, with $\fRz=-5$ and $-6$ respectively, which overlap in the panels that do not involve $\fRz$. Off-diagonal panels show the two-dimensional projections and diagonal panels the one-dimensional marginal distributions.~\plotscript{haloemu/campaigns/plot_cosmo_params.py}}
  \label{fig:cosmo-params}
\end{figure}

The $\Lambda$CDM simulations use the \ac{PM} N-body code \textsc{glam} \citep{Klypin:2017iwu,Klypin:2021MNRAS.504..769K} and the $\fR$ counterparts use its \ac{MG} extension, \textsc{mg-glam} \citep{Hernandez-Aguayo:2021_twin_paper,Ruan:2022JCAP...05..018R}, which solves the nonlinear scalar field equation on the same mesh. 
Each run evolves $2048^3$ particles on a $4096^3$ force mesh (with a cell size of $0.25\Mpch$) and resolves haloes down to $\sim10^{12.4}\hMsun$ at $z=0.25$ for $\Omega_{\rm m0}\approx0.3$ \citep{Ruan:2022JCAP...05..018R}. 
We build the emulators at $z=0.25$. 
Figure~\ref{fig:cosmo-params} shows how the training cosmologies sample the parameter space.

The training set is complemented by three suites of 100 realisations at the Planck cosmology \mbox{\citep{Planck15Parameters:2016A&A...594A..13P}}, with $\Omega_{\rm m0}=0.3089$, $h=0.6774$, $n_{\rm s}=0.9667$ and $S_8=0.8280$ (or $\sigma_8 = 0.8159$): a $\Lambda$CDM suite, a weakly-screened (F5; $\fRz=-5$) and a strongly-screened (F6; $\fRz=-6$) model. 
The first five realisations of the $\Lambda$CDM, F5 and F6 suites share the \ac{IC}s of the training set; the others are independent of them. 
A given realisation has the same \ac{IC} in all three suites. 

The \ac{SEM} of a full suite is $\sim1/\sqrt{20}$ times that of the five-realisation mean of a given training cosmology, which makes these suites a reference for the offset of the training data caused by sample variance, and for its correction (see Appendix~\ref{sec:noise}). 
For every statistic the training data vector is the mean over the five realisations of a training cosmology, with the \ac{SEM} across the five realisations as its uncertainty.

\section{Emulation framework}
\label{sec:framework}

In Table~\ref{tab:emulated} we list, for each property, the quantity that is emulated in $\Lambda$CDM and the boost that carries the $\fR$ signal.

\begin{table*}
\centering
\caption{Summary of the emulated quantities in this work. 
For each matter or halo property the table gives the quantity emulated in $\Lambda$CDM, the seed-paired boost that carries the $\fR$ signal (Section~\ref{sec:boost}), and the figure that compares the prediction with the simulations. 
All are emulated with the principal component analysis and Gaussian-process regression as described in Sections~\ref{sec:gp} and \ref{sec:pca}, except the linear bias, which is a polynomial (Section~\ref{sec:xihh}). }
\label{tab:emulated}
\setlength{\tabcolsep}{5pt}
{\footnotesize
\begin{tabular}{llll}
\toprule
Target property & Emulated quantity ($\Lambda$CDM) & $\fR$ boost & Figure \\
\midrule
matter power spectrum $\pkmm(k)$ & $\ln[\pkmm/P_{\rm lin}]$ & $\pkmm^{\fR}/\pkmm^{\Lambda{\rm CDM}}$ & Fig.~\ref{fig:pk-frn1} \\
halo mass function $n(>M)$ & $n/n_{\rm T08}$ & $B/B_{\rm ref}$, $B=n_{\fR}/n_{\Lambda{\rm CDM}}$ & Figs~\ref{fig:hmf-signal}, \ref{fig:hmf-fiducial} \\
halo correlation function $\xhh(r\,|\,n_1,n_2)$ & & & Fig.~\ref{fig:xihh-full} \\
\quad linear bias $b_1$, amplitude $\alpha_0$ & $b_1/b_{\rm T10}(>M_{n})$; $\alpha_0$ & $b_1^{\fR}/b_1^{\Lambda{\rm CDM}}$ & -- \\
\quad small-scale ratio & $\mathcal{A}=\xhh/\xi_{\rm PT}$ & $\mathcal{A}^{\fR}-\mathcal{A}^{\Lambda{\rm CDM}}$ & -- \\
pairwise velocity moments $(r\,|\,n_1,n_2)$ & \multicolumn{3}{l}{companion paper (Section~\ref{sec:vel})} \\
\bottomrule
\end{tabular}}
\end{table*}

\subsection{Gaussian-process regression}
\label{sec:gp}

We emulate each measured statistic, binned in $N_{\rm bin}$ bins, as a function of the cosmological parameters $\thetavec$ by combining \ac{PCA} with Gaussian-process (\ac{GP}) regression. 

Each input parameter is rescaled to zero mean and unit variance over the training cosmologies, $\tilde{\thetavec}=(\thetavec-\boldsymbol{\mu}_{\thetavec})/\boldsymbol{\sigma}_{\thetavec}$, where $\boldsymbol{\mu}_{\thetavec}$ is the mean of $\thetavec$ over the 64 training cosmologies and $\boldsymbol{\sigma}_{\thetavec}$ the variance of $\thetavec$. The GP assumes that the values of a quantity at two cosmologies are correlated, with a covariance decreasing smoothly with their separation in parameter space,
\begin{equation}
  k(\tilde\thetavec_1,\tilde\thetavec_2)
  = A^2\, \exp\!\Big[-\frac12\sum_d
    \left(\tilde\theta_{1,d} - \tilde\theta_{2,d}\right)^2/\ell_d^2\Big],
\end{equation}
where $A$ is the amplitude of the variations and $\ell_d$ is the correlation length along dimension $d$ of the parameter space, which is different along each dimension. The errors of different training cosmologies are assumed as uncorrelated, and the measurement at cosmology $i$ is assigned the variance
\begin{equation}
  \sigma_i^2={\rm SEM}_i^2+\sigma_{\rm min}^2+\sigma_{\rm add}^2,
\end{equation}
where ${\rm SEM}_i$ is the standard error of the mean (SEM) of the simulation measurement, $\sigma_{\rm min}$ a fixed minimum error and $\sigma_{\rm add}$ an additional error.

The free parameters, $A$, $\ell_d$ and $\sigma_{\rm add}$, are obtained by maximising the marginal likelihood of the training data using the L-BFGS-B algorithm, started from ten random points. With fewer starting points the fit of the $\fR$ boosts does not always converge, especially in the screened high-mass tail of the mass function (Section~\ref{sec:hmf}).

\subsection{Principal component analysis}
\label{sec:pca}

For each training cosmology and a statistic $Y(\thetavec)$, measured in $N_{\rm bin}$ bins, 
we do the following \ac{PC} decomposition
\begin{equation}
  Y(\thetavec) \simeq \bar Y + \sum_{k=1}^{K} c_k(\thetavec)\,\phi_k ,
  \label{eq:pca}
\end{equation}
where $\bar Y$ is the average of $Y$ over the training cosmologies and $\phi_k$ ($k=1\cdots K$) are the $K$ leading \ac{PC}s. Each \ac{PC} coefficient, $c_k$, is emulated by its own \ac{GP}. 

Before the decomposition, each bin is divided by the median of its \ac{SEM} over the training cosmologies, so that the leading components describe the variations that are largest relative to the noise, rather than those of largest amplitude. 
The errors of the coefficients are obtained by projecting the \ac{SEM} of each bin onto the $K$ retained components. 
Quantities that are always positive are emulated in logarithm, for which $Y$ and $\bar Y$ in Eq.~(\ref{eq:pca}) are replaced by $\ln Y$ and its average, respectively. The error of the emulator prediction is converted back by first-order error propagation.

\subsection{Validation strategy}
\label{sec:protocol}

We validate each emulator in four ways:
\begin{itemize}
    \item \ac{LOO} tests, in which one training cosmology at a time is removed and predicted from the rest. Cosmologies farther than $2.5\sigma$ from the centre of the rescaled parameter space (8 of the 64 in $\Lambda$CDM cosmologies, and 12 in $f(R)$ gravity) are kept in the training set but never used as test points, because removing a point at the edge tests extrapolation rather than interpolation. We refer to the remaining test points as interior cosmologies;
    \item a comparison of the \ac{LOO} error with the \ac{SEM};
    \item a comparison with the predictions of the fiducial suites, which are not part of the training set; and
    \item physical checks specific to each statistic.
\end{itemize}
We quote fractional \ac{RMS} errors and residuals in units of the simulation noise, $\chi\equiv({\rm pred}-{\rm data})/{\rm SEM}$, so that $|\chi|<1$ means that the prediction lies within the noise.
Fractional errors are quoted only where the quantity does not change sign.

\subsection{The paired boost}
\label{sec:boost}

Each $\fR$ training simulation shares the \ac{IC} of its $\Lambda$CDM counterpart (Section~\ref{sec:sim}). We therefore emulate the response of a statistic $X$ to \ac{MG}, not the statistic itself,
\begin{equation}
  X^{\fR}(\thetavec_5) = B(\thetavec_5)\, X^{\Lambda{\rm CDM}}(\thetavec_4),
  \qquad
  B = \frac{X^{\fR}}{X^{\Lambda{\rm CDM}}}\bigg|_{\rm paired},
  \label{eq:boost}
\end{equation}
where the boost $B$ is measured between paired realisations and, to make a prediction, multiplied by a $\Lambda$CDM emulator for the same statistic. 
It is common practice for the nonlinear matter power spectrum in \ac{MG} to be predicted in this way \citep[e.g.][]{Brando:2022JCAP...09..051B,Sletmoen:2024A&A...689A..39S,Fremstad:2025A&A...702A.120F}.
For some quantities we use the paired difference instead of the ratio (Table~\ref{tab:emulated}).

The boost is easier to emulate than the statistic itself, for two reasons. First, most of the \ac{SV} cancels. The median relative \ac{SEM} of the $\pkmm$ boost is only $0.004\%$, against $0.24\%$ for the power spectrum itself, a factor of ${\sim}60$ smaller. 
For halo mass functions the reduction is smaller, a factor of $3$--$6$ depending on the mass threshold, because in paired simulations density peaks collapse into the same haloes but their masses can still scatter across a threshold. 
Second, the dependence on the background cosmology largely cancels out too. 
The \ac{GP} then only has to describe the MG boost and its weaker dependence on the background cosmology, for which 64 training cosmologies are sufficient.

This choice is central to the result of the paper. Emulating the $\fR$ statistics directly over the five parameters is far less accurate: the interior \ac{LOO} error does not fall below $2.2\%$ for $n(>M)$ and $2.3\%$ for $\pkmm$, whatever the number of \ac{PC}s, because 64 cosmologies are too few to describe both the background dependence and the screened response to $f_{R0}$. With the boost it falls to $0.55\%$ and $0.35\%$, and the remaining error is dominated by the $\Lambda$CDM emulators, not by the boost emulators.

\section{Matter power spectrum}
\label{sec:matter}

\begin{figure}
  \includegraphics[width=\columnwidth]{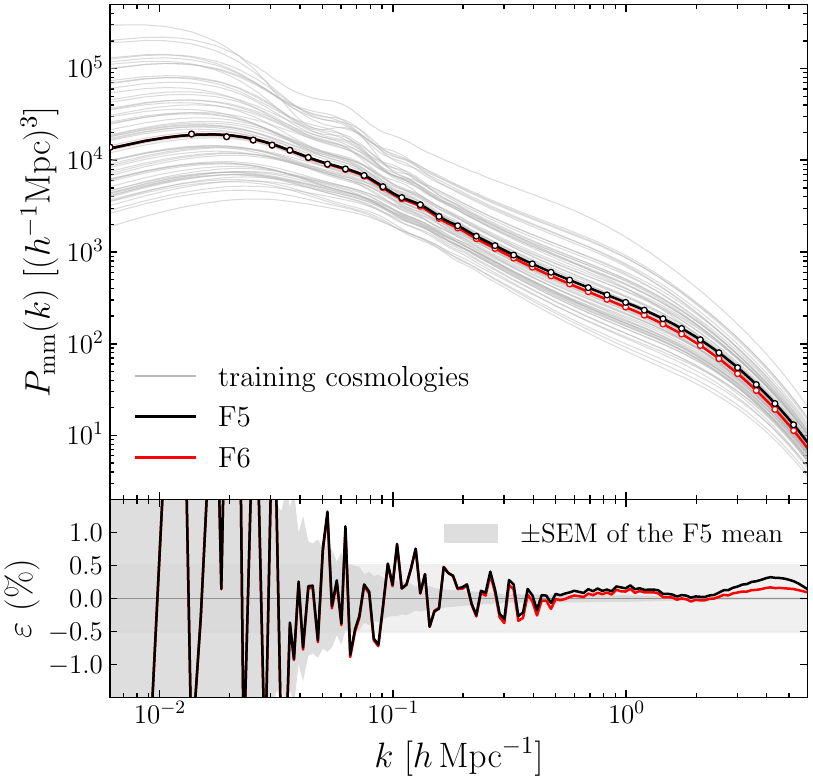}
  \caption{Nonlinear matter power spectrum in $\fR$ gravity at redshift $0.25$. Grey lines show the training cosmologies (means of five realisations, after the correction described in Appendix~\ref{sec:noise}). Points show the means of the F5 (black) and F6 (red) fiducial suites, and solid lines their emulator predictions. The lower panel shows the fractional differences of the predictions from the simulation measurements for F6 and F5, with the error of the F5 mean as a grey band. Over $k=0.1$--$6\hMpc$, where sample variance is small, the \ac{RMS} difference is $0.2\%$ for both models.
  \plotscript{haloemu/campaigns/plot_pk_mm.py}}
  \label{fig:pk-frn1}
\end{figure}

We measure the nonlinear matter power spectrum $\pkmm(k)$ of each realisation at 147 wavenumbers over $k=0.006$--$12\hMpc$, where the upper limit is the Nyquist wavenumber $k_{\rm Ny}$ of the simulations. We emulate it up to $k=6\hMpc=k_{\rm Ny}/2$, in two parts: a $\Lambda$CDM emulator and an $\fR$ boost (Section~\ref{sec:boost}).

For $\Lambda$CDM, we emulate the ratio to linear theory,
\begin{align}
    R(k;\thetavec)=\pkmm(k;\thetavec)/P_{\rm lin}(k;\thetavec),
\end{align}
where $P_{\rm lin}$ is calculated using the Eisenstein--Hu transfer function~\citep{Eisenstein:1998ApJ...496..605E} as implemented in \textsc{colossus}\footnote{\url{https://bdiemer.bitbucket.io/colossus/}} \citep{Diemer:2018ApJS..239...35D.COLOSSUS}. 
We apply the \ac{PCA} (Section~\ref{sec:pca}) to $\log R$.
The training data are the five-realisation means of the training cosmologies, corrected for the systematic offset in their shared \ac{IC}s as described in Appendix~\ref{sec:noise}.

For $\fR$ gravity, we emulate the boost Eq.~(\ref{eq:boost}), 
and multiply it by the prediction of the $\Lambda$CDM emulator. We take this ratio from the uncorrected spectra, because the large-scale fluctuations shared by the pair already cancel out in it. Correcting the two spectra first would be less accurate, because their Zel'dovich terms differ and the difference does not cancel in the ratio. As a check, we compare the F5 realisations that share the training \ac{IC} with the independent ones: the uncorrected ratio agrees to $0.003\%$--$0.03\%$, and the ratio of corrected spectra to $0.02\%$--$0.04\%$.

Over $k=0.1$--$6\hMpc$, the $\fR$ prediction has an interior \ac{LOO} error of $0.35\%$ \ac{RMS}.
This is close to that of the $\Lambda$CDM emulator alone ($0.4\%$), and far below the $2.3\%$ obtained by emulating the $\fR$ spectrum directly. Compared with the fiducial suites, the \ac{RMS} difference is $0.2\%$ for both F5 and F6 (Fig.~\ref{fig:pk-frn1}). For $\Lambda$CDM it is also $0.2\%$, but this is not an independent test, because the fiducial realisations are used to correct the sample variance. At $k<0.1\hMpc$, the differences are consistent with the sample variance of the fiducial means ($\chi=1.1$). 


\section{Halo mass function}
\label{sec:hmf}

The abundance of haloes as a function of mass is sensitive to cosmology and to the fifth force, and can be inferred from observations. We emulate the \textit{cumulative} mass function $n(>M)$ rather than the differential one, ${\dd{n}}/{\dd{\log M}}$, because it is smoother and decreases monotonically with mass. We obtain it by summing a histogram of halo counts in $0.1$-dex bins over $12.5\le\log_{10}M/[\hMsun]<15.5$, and keep the thresholds at which the mean count per bin is at least 10 in every training cosmology. 

The emulator {again} has two parts, as described in Section~\ref{sec:boost}. For $\Lambda$CDM, we emulate the ratio of measured $n(>M)$ to a fitting formula (Section~\ref{sec:hmf-lcdm}).
For $\fR$ gravity, we emulate the boost
\begin{equation}
    B = \frac{n_{\fR}(>M)}{n_{\Lambda{\rm CDM}}(>M)}
    \label{eq:hmf-boost}
\end{equation}
divided by an analytical model of chameleon screening (Section~\ref{sec:hmf-fr}).

\begin{figure*}
  \includegraphics[width=0.8\textwidth]{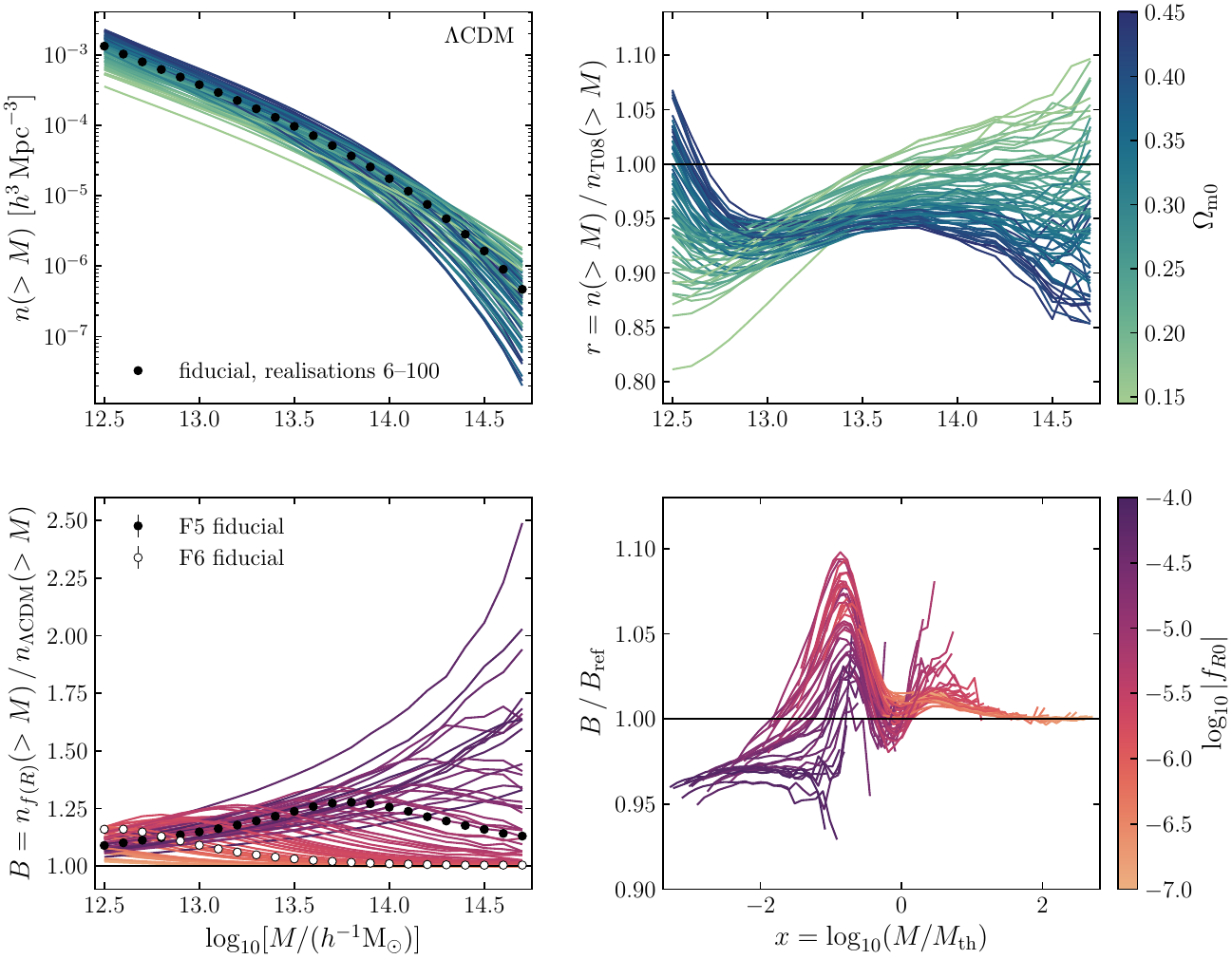}
  \caption{$z=0.25$ \acl{HMF} (\ac{HMF})\acused{HMF} in the training cosmologies.
  \textit{Top left}: the cumulative \ac{HMF} of each $\Lambda$CDM cosmology, coloured by $\Omega_{\rm m0}$ (means of five realisations, corrected for sample variance as described in Appendix~\ref{sec:noise}). Points show the mean of realisations 6--100 of the fiducial suite.
  \textit{Top right}: its ratio $r$ to the \citet[][T08]{Tinker:2008ApJ...688..709T.HMF} fitting function evaluated for each cosmology, which is the quantity emulated for $\Lambda$CDM.
  \textit{Bottom left}: the $\fR$ boost $B$, cf.~Eq.~\eqref{eq:hmf-boost}, coloured by $\fRz$; points show the boost measured in the F5 (filled) and F6 (open) fiducial suites.
  \textit{Bottom right}: $B$ divided by the screening reference $B_{\rm ref}$, cf.~Eq.~(\ref{eq:bref}), which is the quantity emulated for $\fR$ gravity, against the mass in units of the screening mass, $x=\log_{10}(M/M_{\rm th})$. \plotscript{haloemu/campaigns/plot_hmf_ratio.py}}
  \label{fig:hmf-signal}
\end{figure*}

\subsection{The $\Lambda$CDM emulator: the ratio to a fitting formula}
\label{sec:hmf-lcdm}

Across the training cosmologies, $n(>M)$ varies by a factor of $6$ at $10^{12.5}\hMsun$ and of $90$ at $10^{14.7}\hMsun$ (Fig.~\ref{fig:hmf-signal}, top left panel). Most of this variation is captured by the \citet{Tinker:2008ApJ...688..709T.HMF} mass function (hereafter T08). We evaluate T08 for each cosmology using the \mbox{\citet{Eisenstein:1998ApJ...496..605E}} linear power spectrum with halo mass defined at the virial overdensity \citep{Bryan:1998ApJ...495...80B}, and integrate up to $10^{15.5}\hMsun$, the upper edge of our measurement. The ratio
\begin{align}
    r(M) = \frac{n(>M)}{n_{\rm T08}(>M)}
\end{align}
stays between $0.81$ and $1.10$ (Fig.~\ref{fig:hmf-signal}, top right), which we emulate.

We apply the \ac{PCA} of Section~\ref{sec:pca} to the ratio $r$, keeping $K=4$ components, and emulate each \ac{PC} coefficient with \ac{GP} over the four $\Lambda$CDM parameters $\thetavec_4$. The trained emulator predicts $r_{n_{\rm T08}}$. Since the $n_{\rm T08}$ fitting formula captures most of the cosmology dependence, emulating the ratio rather than the mass function itself halves the interior \ac{LOO} error. 

\subsection{The $\fR$ emulator: the boost relative to a screening reference}
\label{sec:hmf-fr}

The modified gravity boost $B$ of a training cosmology is the mean of its five paired ratios. $B$ is the strongest and most nonlinear \ac{MG} signal among all the statistics we emulate: across the training cosmologies, $B-1$ ranges from $2\%$--$18\%$ at $10^{12.5}\hMsun$ and from $0$--$150\%$ at $10^{14.7}\hMsun$ (Fig.~\ref{fig:hmf-signal}, bottom left). Its shape reflects the \textit{chameleon screening transition}~\citep{Zhao:2011PhRvL.107g1303Z,Borisov:2012PhRvD..85f3518B,Cataneo:2016JCAP...12..024C,Shi:2017MNRAS.469..705S,Hu:2018MNRAS.476L..65H.cham,Mitchell:2019MNRAS.487.1410M,Collier:2024MNRAS.534.2204C}: haloes well below a screening mass $M_{\rm th}$ feel the fifth force and are more abundant, while haloes well above it are screened and their aboundance is similar to that of $\Lambda$CDM. 
As a result, $B$ has a peak that moves through the mass range as $|f_{R0}|$, and time, change. A feature that moves in mass is difficult to emulate at fixed mass thresholds. We therefore proceed in two steps: divide $B$ by an analytical model of the transition  $B_{\rm ref}$, and then emulate $B/B_{\rm ref}$ as a function of the mass in units of $M_{\rm th}$.

The analytical model follows \citet{Li:2011PhRvD..84h4033L}. Without screening, the linear growth of $\fR$ gravity enhances the \ac{RMS} linear density fluctuation smoothed with a spherical window with enclosing mass $M$, $\sigma(M)$, by the fraction
\begin{align}\label{eq:epsilon_M_lin}
\epsilon(M) = \frac{\sigma_{\fR}(M)}{\sigma_{\Lambda{\rm CDM}}(M)} - 1.
\end{align}
Screening removes this enhancement above $M_{\rm th}$, which we describe by an effective fluctuation
\begin{align}
  \sigma_{\rm eff}&=\sigma_{\Lambda{\rm CDM}}
  \left[1+\frac{A\,\epsilon}{1+(M/M_{\rm th})^{\beta}}\right], \label{eq:sigma-eff} \\
  M_{\rm th}&=M_0\left(\frac{|f_R(z)|}{10^{-5}}\right)^{p}
  \left(\frac{\Omega_{\rm m0}}{0.3}\right)^{q}.
\end{align}
Here $A$ sets the amplitude of the enhancement and $\beta$ the sharpness of the transition, while $M_0$, $p$ and $q$ describe the dependence of the screening mass on the background field $f_R(z)$ and matter density. The reference boost is the ratio of the T08 abundances evaluated with $\sigma_{\rm eff}$ and with $\sigma_{\Lambda{\rm CDM}}$,
\begin{align}
    B_{\rm ref} = \frac{ n_{\rm T08}(>M; \sigma_{\rm eff}) }{ n_{\rm T08}(>M; \sigma_{\Lambda{\rm CDM}}) }.  \label{eq:bref}
\end{align}
We fit the five parameters to the boosts of the training cosmologies, and find $\log_{10}M_0/[\hMsun]=14.60$, $p=1.29$, $q=-0.05$, $\beta=1.94$ and $A=0.89$ at redshift $z = 0.25$.
The ratio $B/B_{\rm ref}$ then lies between $0.93$ and $1.10$ (Fig.~\ref{fig:hmf-signal}, bottom right).

We emulate $B/B_{\rm ref}$ as a function of cosmology and of the mass in units of the screening mass,
\begin{align}
    x=\log_{10}\qty(\frac{M}{M_{\rm th}}).
\end{align}
In this variable the screening transition stays at a fixed position (Fig.~\ref{fig:hmf-signal}, bottom right): wherever the peak of $B$ falls inside the trained masses, it lies $0.7$ dex below $M_{\rm th}$. Each cosmology now covers a different range of $x$, so that the \ac{PCA} of Section~\ref{sec:pca}, which needs common bins, cannot be used. 
Instead, we fit a single \ac{GP} with six inputs, $(\thetavec_5,x)$, that can make predictions for all mass thresholds of all training cosmologies. 
The predicted $\fR$ mass function is
\begin{align}
    n_{\fR}(>M)=\qty[\frac{B}{B_{\rm ref}}](\thetavec_5,x)\;B_{\rm ref}\;n_{\Lambda{\rm CDM}}(>M),
\end{align}
where the first factor is the \ac{GP} prediction and $n_{\Lambda{\rm CDM}}$ is the emulator of Section~\ref{sec:hmf-lcdm}. Compared with applying the \ac{PCA} to $B$ at fixed mass thresholds, this reduces the \ac{LOO} error of the boost from $0.4\%$ to $0.2\%$ below $10^{14.2}\hMsun$, and from $1.6\%$ to $0.7\%$ above.

\begin{figure}
  \includegraphics[width=\columnwidth]{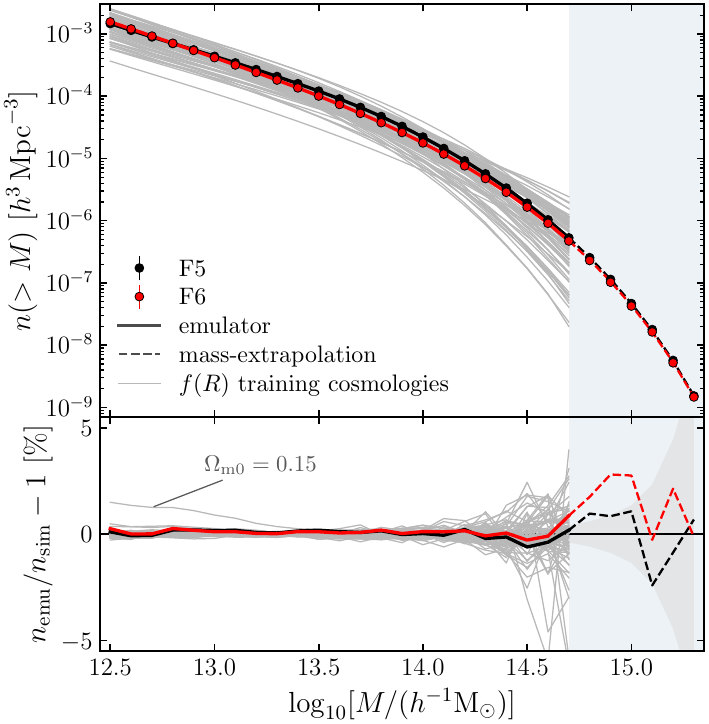}
  \caption{A check of the $\fR$ \ac{HMF} emulator using the F5 (black) and F6 (red) fiducial suites at $z=0.25$: points with error bars show the mean of the independent realisations (6--100), and lines the emulator predictions. Dashed lines in the grey shaded region show where it is extrapolated above the highest trained threshold. Thin grey lines show the corrected five-realisation means of the $\fR$ training cosmologies. \textit{Lower panel}: the fractional difference between emulator predictions and simulations: the grey band is the \ac{SEM} of F5, and the grey curves the fractional differences for the training cosmologies themselves. The labelled curve is the cosmology with the lowest matter density, $\Omega_{\rm m0}=0.15$ (with $\fRz=-7$), the only one that differs by more than $0.5\%$ below
  $10^{14}\hMsun$.\ \plotscript{haloemu/campaigns/plot_hmf_ratio.py}}
  \label{fig:hmf-fiducial}
\end{figure}

\subsection{Validation}
\label{sec:hmf-validation}

Fig.~\ref{fig:hmf-fiducial} summarises the tests.
In the \ac{LOO} test we remove one cosmology at a time and refit everything, including the screening parameters. For the interior cosmologies, the $\fR$ prediction is accurate to $0.2\%$ ($1.0\%$) below (above) $10^{14.2}\hMsun$, against $0.14\%$ ($0.9\%$) for $\Lambda$CDM. The boost therefore adds little to the $\Lambda$CDM error, which above $10^{14.2}\hMsun$ is determined by the noise of the five realisations.

These errors are optimistic, for two reasons. First, the \ac{LOO} test cannot see the sample-variance correction of Appendix~\ref{sec:noise}, because the same correction is applied to the training data and to the removed cosmology. Second, all training cosmologies share the same five \ac{IC}s, so their noise is correlated and the \ac{GP} only partly reproduces it: below $10^{14.2}\hMsun$ the $\Lambda$CDM error ($0.14\%$) is smaller than the noise of a five-realisation mean ($0.19\%$), which even a perfect emulator could not achieve. An independent test therefore requires new fiducial suites.

When compared with the mean of the independent realisations of each fiducial suite, the emulators are accurate to $0.2\%$ \ac{RMS} over the trained thresholds in $\Lambda$CDM, F5 and F6: $0.1\%$ below $10^{14.2}\hMsun$ and $0.3\%$--$0.4\%$ above. Because the correction is calibrated on the same realisations, this tests the emulator and the correction together. Without the correction, the \ac{RMS} error above $10^{14.2}\hMsun$ rises to $0.4\%$--$0.7\%$. The boost does not depend on the correction: the emulated $B$ agrees with that of the independent pairs of realisations to better than $0.1\%$ below $10^{14.2}\hMsun$, and to $0.3\%$ ($0.1\%$) above for F5 (F6).

\subsection{Extrapolation beyond the trained masses}
\label{sec:hmf-extrapolation}

\begin{figure}
  \includegraphics[width=\columnwidth]{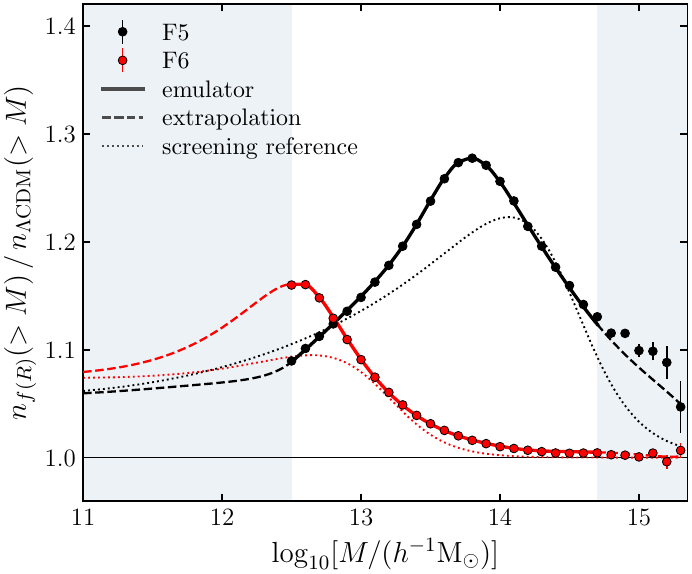}
  \caption{Ratio of the $\fR$ to the $\Lambda$CDM cumulative mass functions for the F5 (black) and F6 (red) fiducial cosmologies. Solid lines show the emulator prediction over the trained masses, dashed lines its extrapolation (shaded regions), and dotted lines the screening reference $B_{\rm ref}$, Eq.~(\ref{eq:bref}). Points with error bars show the ratio measured from the pairs of independent realisations ($6$--$100$) of the fiducial suites, at thresholds with at least 20 $\Lambda$CDM haloes in total.\ \plotscript{haloemu/campaigns/plot_hmf_ratio.py}}
  \label{fig:hmf-ratio-continuation}
\end{figure}

Above the highest trained threshold limited by the 5-box noise level, $M=M_{\rm e}$, the emulators extrapolate $n(>M)$ (as shown in the dashed lines of Fig.~\ref{fig:hmf-fiducial}). For $\Lambda$CDM, the ratio to the T08 formula is held at its largest trained halo mass value, $n(>M)=r(M_{\rm e})\,n_{\rm T08}(>M)$. For $\fR$ gravity, the \ac{GP} of Section~\ref{sec:hmf-fr} gives $B/B_{\rm ref}$: the values of $x$ reached above $M_{\rm e}$ are covered by training cosmologies with a lower screening mass $M_{\rm th}$\footnote{This is an approximation. However, we have checked that the halo mass bins where this is needed contribute little to the overall prediction of the \ac{HSM}. We plan to revisit this extrapolation with larger-box simulations in future, which will give less noisy predictions of halo counts here.}. We do not allow $B$ to fall below $1$ (Fig.~\ref{fig:hmf-ratio-continuation}). Compared against the independent realisations, the extrapolated $n(>M)$ is accurate to $1.8\%$ ($\Lambda$CDM), $1.3\%$ (F5) and $2.0\%$ (F6) at \ac{RMS} over $10^{14.8}$--$10^{15.3}\hMsun$, over which range the error of the measured 100-box mean grows from $0.6\%$ to $8\%$.

Below the lowest trained mass, $M_{\rm min}=10^{12.5}\hMsun$, we extrapolate the boost $B$ down to $10^{11}\hMsun$.
The extrapolation is guided by the unscreened limit: haloes far below the screening mass $M_{\rm th}$ feel the full fifth force, and their abundance is enhanced by the amount given by linear $\fR$ growth \citep{Li:2011PhRvD..84h4033L}, Eq.~(\ref{eq:epsilon_M_lin}).
The reference of Eq.~(\ref{eq:bref}) has this limit built in, so the extrapolated boost should approach the reference towards low mass.
At $M_{\rm min}$, however, the emulator differs from the reference by a small factor, and we let this factor decay smoothly to one as $M$ becomes sufficiently smaller than $M_{\rm min}$.
To do so, we write the ratio $R$ of the \textit{differential} mass functions in $\fR$ gravity and $\Lambda$CDM as
\begin{equation}
  R(M)=R_{\rm ref}(M)\,q_{\rm min}^{(M/M_{\rm min})^{\beta}},
\end{equation}
where $R_{\rm ref}$ is the same ratio for the reference, $q_{\rm min}$ is the value of $R/R_{\rm ref}$ given by the emulator in the lowest trained bin, and $\beta$ is the exponent that controls the screening transition in Eq.~(\ref{eq:sigma-eff}).
By construction, $R$ joins the emulator continuously at $M_{\rm min}$ and tends to $R_{\rm ref}$ at low mass.
The cumulative boost follows by integrating $R(M)$ over the $\Lambda$CDM mass function.
It continues to decrease slowly towards low mass (Fig.~\ref{fig:hmf-ratio-continuation}), with a negligible change of slope at $M_{\rm min}$ ($0.02$ per dex \ac{RMS} over the training cosmologies).

This extrapolation is not tested, because the simulations do not resolve haloes below $10^{12.5}\hMsun$ and the form above cannot be calibrated there.
There is also a sign that the reference does not fully capture the mass dependence at the low-mass end: for strong fields such as F5, the emulated $B$ declines towards low mass about twice as fast as the reference over $10^{12.5}$--$10^{13}\hMsun$. We will defer a more accurate emulator in this regime to future work using higher-resolution simulations.

\section{Halo--halo correlation functions}
\label{sec:xihh}

We model the real-space correlation functions of halo samples selected by number density with one-loop \ac{LPT} on large scales and with a correction measured in the simulations on small scales. 
The theoretical prediction is computed for each cosmology, so that above $50\Mpch$ only the bias parameters of each model are emulated. 
Below this scale, a smooth \textit{ratio} to a reference is emulated.
In $\fR$ gravity the bias and the small-scale ratio are boosts with respect to their $\Lambda$CDM counterparts.

\subsection{Samples and training data}
\label{sec:xihh-samples}

As in \citet{Nishimichi:2019ApJ...884...29N,Kobayashi:2020PhRvD.102f3504K} and \citet{Cuesta-Lazaro:2023MNRAS.523.3219C}, let us consider the correlation function of two halo samples of \emph{fixed} cumulative number density $n_i \equiv n(>M_i)$ and $n_j$, denoted by $\xhh(r\,|\,n_i,n_j;\thetavec)$.

In each realisation the haloes are ranked by mass and the most massive $n L^3$ are selected, so that the pair-counting noise is comparable across the training cosmologies, even though the corresponding mass cut varies with cosmology.
28 halo catalogues are produced, with $\log_{10}[n/(h^3\,{\rm Mpc}^{-3})]=-2.9$ to $-5.5$ in steps of $0.1$, which at the $\Lambda$CDM fiducial cosmology corresponds to mass cuts from $10^{12.5}$ to $10^{14.4}\hMsun$. 
The samples are nested, which gives 28 auto-correlations and 378 cross-correlations.
We measure $\xhh$ in 40 separation bins over $0.5$--$120.5\Mpch$, and train the emulators on the five realisations of each training cosmology.
For pairs of samples both of which satisfy $\log_{10}n\ge-4.2$, where sample variance dominates the total noise level, the training data are corrected for the shared initial phases as described in Appendix~\ref{sec:noise}. For pairs where at least one sample has $\log_{10}n<-4.2$, the total noise level is dominated by sparsity and no such correction is applied.

\subsection{The model}
\label{sec:xihh-model}

\subsubsection{Fitting of linear halo bias}

Following \citet{Vlah:2016JCAP...12..007V} and \citet{Chen:2020JCAP...07..062C} \citep[see also][]{Matsubara:2008PhRvD..78h3519M,Carlson:2013MNRAS.429.1674C}, we write the correlation function of samples $i$ and $j$ in $\Lambda$CDM as
\begin{equation}
  \xi_{{\rm PT},ij}(r)=\sum_{a,b}\beta_a^{(i)}\,\beta_b^{(j)}\,
  T_{ab}(r;\thetavec)+\alpha_0\,C(r;\thetavec)-1,
  \label{eq:xihh-backbone}
\end{equation}
where $T_{ab}$ are the 1-loop terms of convolutional \ac{LPT}, one for each product of bias parameters, computed with
\textsc{velocileptors}\footnote{\url{https://github.com/sfschen/velocileptors}}, and $C$ is the counterterm template, both of which
depend only on cosmology. The bias vector of a sample is $\displaystyle\boldsymbol\beta = \big(1,b_1^{\rm L},b_2^{\rm L},0,0\big)$, where only the Eulerian linear bias $b_1=1+b_1^{\rm L}$ is free, while the quadratic bias follows the mean relation \citep{Lazeyras:2016JCAP...02..018L},
\begin{equation}
  b_2^{\rm L}=0.412-2.143\,b_1+0.929\,b_1^2+0.008\,b_1^3
  -\frac{8}{21}\,b_1^{\rm L},
  \label{eq:b2-lazeyras}
\end{equation}
in which the polynomial is their fit to the Eulerian quadratic bias and the last term converts it to the Lagrangian one. A single amplitude $\alpha_0$ serves all halo samples of a cosmology. 
The complete bias expansion at this order also has a tidal and a cubic term \citep[e.g.][]{Eggemeier:2019PhRvD..99l3514E}. With these two bias terms set to zero here, $T_{ab}$ follow from the 1-loop Lagrangian power spectrum
\citep{Chen:2020JCAP...07..062C},
\begin{align}
  P_{\rm LPT}(k)&=\int{\rm d}^3q\;e^{i\bm{k}\cdot\bm{q}}\,
  e^{-\frac{1}{2} k_ik_jA^{\rm lin}_{ij}}\,
  \bigg\{1 - \frac{1}{2} k_ik_jA^{\rm loop}_{ij}\nonumber\\
  &\quad + \frac{i}{6}k_ik_jk_kW_{ijk}
  +b_1^{\rm L}\left(2ik_iU_i-k_ik_jA^{10}_{ij}\right)\nonumber\\
  &\quad+(b_1^{\rm L})^2\left(\xi_{\rm lin}+ik_iU^{11}_i
  -k_ik_jU^{\rm lin}_iU^{\rm lin}_j\right)\nonumber\\
  &\quad+b_2^{\rm L}\left(ik_iU^{20}_i-k_ik_jU^{\rm lin}_iU^{\rm lin}_j\right)
  \nonumber\\
  &\quad+2i\,b_1^{\rm L}b_2^{\rm L}\,\xi_{\rm lin}\,k_iU^{\rm lin}_i
  +\frac12 \qty(b_2^{\rm L})^2\xi_{\rm lin}^2\bigg\},
  \label{eq:xihh-plpt}
\end{align}
through its Fourier transform,
\begin{equation}
  \sum_{a,b}\beta_a\beta_b\,T_{ab}(r)-1
  =\int\frac{{\rm d}^3\bm{k}}{(2\pi)^3}\,e^{i\bm{k}\cdot\bm{r}}\,P_{\rm LPT}(k).
  \label{eq:xihh-tables}
\end{equation}
$T_{ab}$ is symmetric in $a$ and $b$, one for each product of bias parameters.
Here $\bm{q}$ is the Lagrangian separation of two points, $\xi_{\rm lin}$ is the linear matter correlation function, and $A_{ij}$, $W_{ijk}$, $U_i$, $A^{10}_{ij}$, $U^{11}_i$ and $U^{20}_i$ are correlators of the linear matter density contrast $\delta$ with the difference $\Delta_i$ of the Lagrangian displacements of the two points, such as $A_{ij}=\langle\Delta_i\Delta_j\rangle$ and $U_i=\langle\delta\,\Delta_i\rangle$, with linear and one-loop parts \citep{Carlson:2013MNRAS.429.1674C,Vlah:2016JCAP...12..007V}. 
The bias parameters are those of the Lagrangian expansion $1+b_1^{\rm L}\delta+\tfrac12b_2^{\rm L}(\delta^2-\langle\delta^2\rangle)$.
The counterterm template $C(r)$ is the same transform of $k^2P_{\rm Zel}(k)$.

\begin{figure}
  \includegraphics[width=\columnwidth]{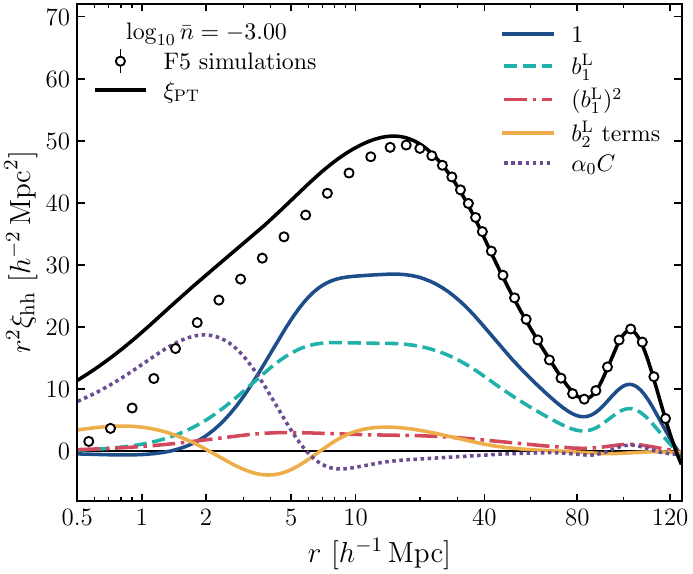}
  \caption{Contributions of the bias expansion terms, Eq.~\eqref{eq:xihh-plpt},
  to $\xi_{\rm PT}$ for one sample in the F5 fiducial cosmology, transformed as in Eq.~\eqref{eq:xihh-tables}: $r^2$ times each term multiplied by its bias parameters, which label the curves. The matter term and the terms in $b_1^{\rm L}$ and $(b_1^{\rm L})^2$ are each close to a multiple of the linear correlation function, so that their sum is close to $b_1^2\,\xi_{\rm lin}$; the three terms with $b_2^{\rm L}$ are drawn together, and $\alpha_0C$ is the counterterm. The five curves add up to the black line. The black line is the full sum of Eq.~\eqref{eq:xihh-backbone} for the sample with $\log_{10}n=-3.00$, and the points are the mean of the $100$ F5 realisations. 
  \plotscript{paper_figs/plot_xihh_pt_tables.py}}
  \label{fig:xihh-tables}
\end{figure}

For $\fR$ gravity, we keep the above $\Lambda$CDM kernels and do not model screening effects, but instead compute $T_{ab}$ from the $\fR$ linear power spectrum, which incorporates the scale-dependent linear growth in the \ac{HS} model.
Figure~\ref{fig:xihh-tables} shows the contribution of each term to
$\xi_{\rm PT}$ for one halo sample in the F5 fiducial cosmology.

For each cosmology, $b_1$ of the 28 samples and $\alpha_0$ are fitted jointly to the 28 measured auto-correlations beyond $30\Mpch$; the 378 cross-correlations are then predictions and not used for fitting $b_1$. The fits have a median $\chi^2$ per \ac{DoF} of $0.59$ in $\Lambda$CDM and $0.61$ in $\fR$, so this theoretical template describes $\fR$ gravity as well as $\Lambda$CDM, with only one free bias parameter per sample.

\subsubsection{Emulator of linear bias}

At fixed number density, the measured bias $b_1$ varies strongly with cosmology, mostly through the mass and the peak height of the selected haloes. We remove this variation with an analytic reference and emulate the ratio $R_b$,
\begin{equation}
  b_1(n,\thetavec)=R_b(\nu,\thetavec)\;
  b_{\rm T10}(>M_{n};\thetavec),
  \label{eq:bias-anchor}
\end{equation}
where $M_{n}$ is the mass above which the $\Lambda$CDM halo number density predicted by the T08 halo mass function is $n$, $b_{\rm T10}(>M)$ is the linear halo bias of \citet{Tinker:2010ApJ...724..878T} averaged over the haloes above $M$, and $R_b$ is a low-order polynomial in the peak height $\nu=\nu(M_{n})$ and in the cosmological parameters. Across the training cosmologies $b_1$ scatters by $19\%$ at fixed number density, but by only $1\%$, the noise of the fits, at fixed $b_{\rm T10}(>M_{n})$.

In $\fR$ gravity the bias is quantified by the boost of a model with respect to its $\Lambda$CDM counterpart for the same $n$,
\begin{equation}
  b_1^{\fR}(n,\thetavec_5)=B_b(n,\thetavec_5)\;
  b_1^{\Lambda{\rm CDM}}(n,\thetavec_4),
  \label{eq:bias-boost}
\end{equation}
whose noise, $0.35\%$--$0.7\%$ at $\log_{10}n\ge-4.7$, is much smaller than that of either $b_1^{\fR}$ or $b_1^{\Lambda{\rm CDM}}$. We emulate the logarithm of $B_b$ using the \ac{GP} with \ac{PCA} as described in Section \ref{sec:gp}.

\subsubsection{Small scales and emulators for full halo correlations}

Below about $30\Mpch$ the above approach fails. 
There we emulate the ratio
\begin{equation}
  \mathcal{A}_{ij}(r)=\frac{\xi_{{\rm hh},ij}(r)}{\xi_{{\rm ref},ij}(r)},
  \label{eq:ss-ratio}
\end{equation}
with
\begin{equation}
    \xi_{{\rm ref},ij}=w\,\xi_{{\rm PT},ij}
  +(1-w)\,b_1^{(i)}b_1^{(j)}\,\xi_{\rm lin},
\end{equation}
where $\xi_{\rm PT}$ is the prediction of Eq.~\eqref{eq:xihh-backbone} with
the emulated $b_1$ and $\alpha_0$, $\xi_{\rm lin}$ is the linear correlation
function, and the weight $w$ goes from $0$ at $3\Mpch$ to $1$ at $10\Mpch$. 
Between these scales it is
\begin{equation}
  w=10s^3-15s^4+6s^5, \qquad s=\frac{\ln(r/3\Mpch)}{\ln(10/3)},
  \label{eq:ss-weight}
\end{equation}
a polynomial in $\ln r$ whose slope and curvature vanish at both ends, so that
$\xi_{\rm ref}$ and its first two derivatives are continuous.
For every pair and cosmology $\mathcal{A}$ is fitted below $50\Mpch$ with a penalised cubic B-spline in $\ln r$.

The prediction of the halo correlation function in the full separation range is
\begin{equation}
  \xhh(r)=W(r)\,\mathcal{A}(r)\,\xi_{\rm ref}(r)
  +\qty[1-W(r)]\,\xi_{\rm PT}(r),
  \label{eq:ss-compose}
\end{equation}
with $W=1$ below $40\Mpch$ and $W=0$ above $50\Mpch$; in between
$W=1-(10t^3-15t^4+6t^5)$ with $t=(r-40\Mpch)/(10\Mpch)$, the polynomial of Eq.~\eqref{eq:ss-weight} taken in $r$ instead of $\ln r$.
Across the $\Lambda$CDM training cosmologies, the values of $\mathcal{A}$ are compressed into 30 principal components, whose weights are emulated with \ac{GP}. For $\fR$ gravity, we emulate the absolute difference, $\Delta\mathcal{A}$, from the $\Lambda$CDM counterpart.

\subsection{Validation}
\label{sec:xihh-validation}

\begin{figure*}
  \includegraphics[width=\textwidth]{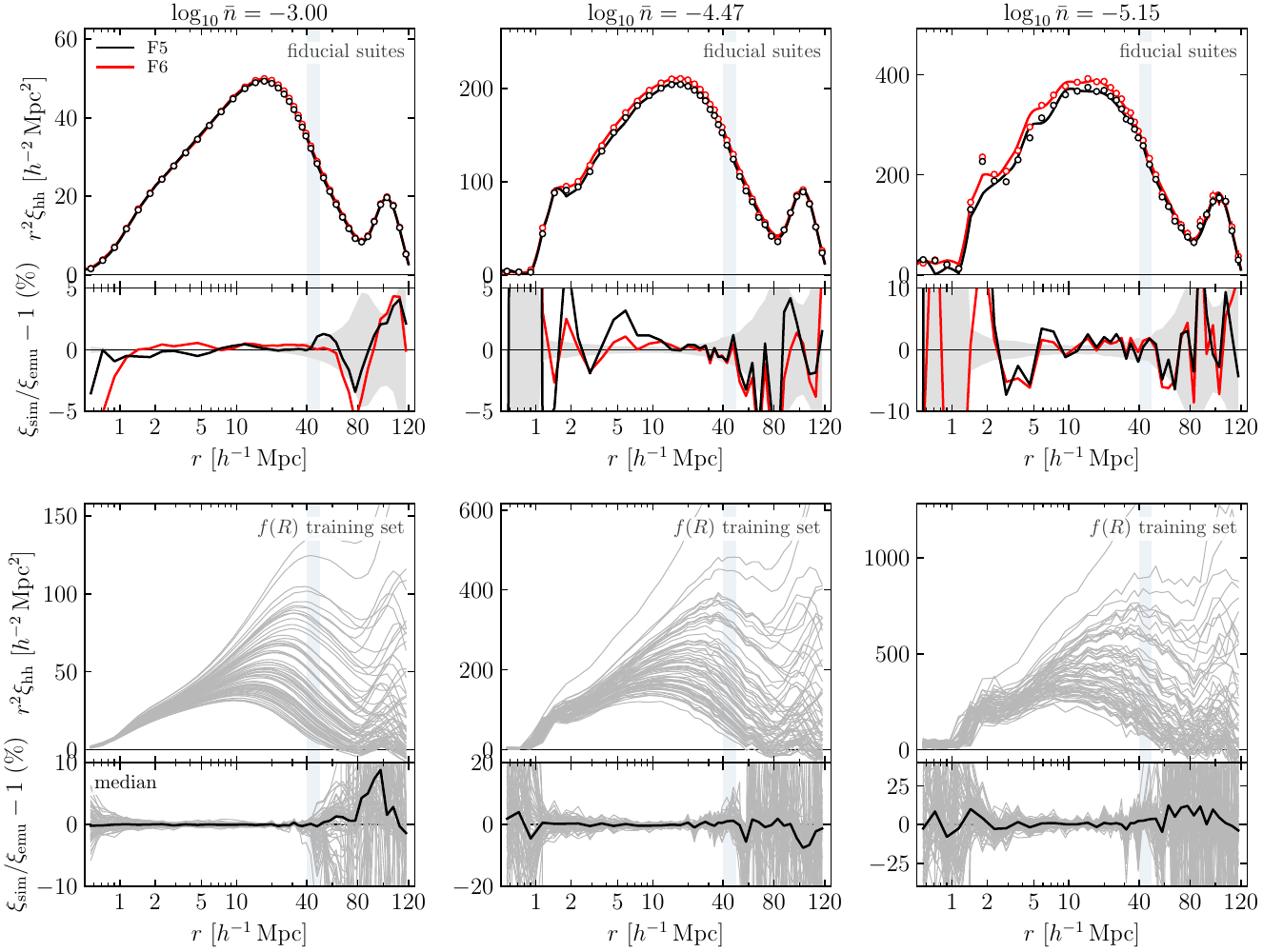}
  \caption{
  Halo correlation function at $z=0.25$ for three samples of fixed number density (columns). 
  \textit{Top row}: $r^2\xhh$ in the F5 (black) and F6 (red) fiducial suites, comparing the mean of the independent realisations (6--100) of simulations (points with error bars) with the emulator predictions (lines). 
  The lower subpanels show their fractional difference, with the error of the F5 mean as grey shaded region. \textit{Bottom row}: the corrected five-realisation means of the $\fR$ training cosmologies (upper panels) and their fractional difference from the predictions by the \ac{LOO} emulator trained on them (lower subpanels), with the median in black. 
  The $r$ axis is logarithmic below $40\Mpch$ and linear above. 
  The shaded vertical strip marks the transition from the small-scale to the perturbation-theory prediction in Eq.~(\ref{eq:ss-compose}).~\plotscript{paper_figs/plot_xihh_pt_fullrange.py}}
  \label{fig:xihh-full}
\end{figure*}

The fiducial suites are not used to train the bias emulators.
Compared with fits to the fiducial suites, the emulated bias is accurate to better than $1\%$ \ac{RMS} over the 28 samples in all three cosmologies.
At fixed number density, the F5 and F6 biases are within $\sim3\%$ of the $\Lambda$CDM one.

We compare the full prediction, Eq.~\eqref{eq:ss-compose}, with the mean of the independent realisations (6--100) of the fiducial test suites (the top row of Fig.~\ref{fig:xihh-full} shows three samples). 
For a typical pair of samples, the \ac{RMS} fractional difference at $r \le 10\Mpch$ is below $0.5\%$ in $\Lambda$CDM and about $1\%$ in F5 and F6, and between $10$ and $50\Mpch$ it is below $1\%$ in all three models. 
Beyond $50\Mpch$ the prediction is perturbation theory alone, which agrees with the measurements to a few percent. We find that perturbation theory fitted individually to each of the three test suites does no better, so that on these scales the accuracy is limited by the theory and not by the emulation. 
The sparsest samples are the least accurate, with differences of a few percent at $r \le 10\Mpch$.

For samples sparser than the trained range, we extrapolate.
$R_b$ (and $B_b$ in $\fR$ gravity) is held at its value for the sparsest trained sample, so that the bias follows $b_{\rm T10}(>M_{n})$, and the correlation function of that sample is scaled by the ratio of the biases.
Tested on five sparser samples of each of the fiducial suites, down to $\log_{10}n=-6.0$ (for masses above $10^{14.6}\hMsun$), the bias is about $2\%$ too high and the correlation functions are recovered to $2\%$--$5\%$ at $5$--$50\Mpch$.
Below $5\Mpch$ the scaling fails, because the exclusion scale grows with halo mass.

\subsection{Correlation functions for mass bins}

We do not train separate emulators for the correlation functions of haloes in mass bins. Instead, we construct them from the emulators for number-density threshold samples.
The emulated mass function converts each bin edge $M_x$ into the cumulative number density above it, $n_x=n(>M_x)$, and the threshold emulator provides $1+\xhh$ for every pair of these densities, with $\ln(1+\xhh)$ linearly interpolated between the 28 trained thresholds.
Because each mass bin is the difference between the two threshold samples at its edges and pair counts are additive, the correlation function for the bins $[M_a,M_b)$ and $[M_c,M_d)$ is
\begin{align}
  1+\xi_{\rm bin} &= \frac{F_{ac}-F_{bc}-F_{ad}+F_{bd}}{(n_a-n_b)(n_c-n_d)}, \notag \\
  F_{xy} &= n_xn_y\,\big[1+\xhh(n_x,n_y)\big],
  \label{eq:massbin}
\end{align}
which is exact for correlation functions averaged over a separation bin.
Taking these differences amplifies the errors of the threshold emulator by roughly $n_a/(n_a-n_b)$---the ratio of the cumulative abundance above the lower bin edge to the abundance within the bin---a factor of $3$--$5$ for $0.1$-dex bins.

\begin{figure*}
  \includegraphics[width=\textwidth]{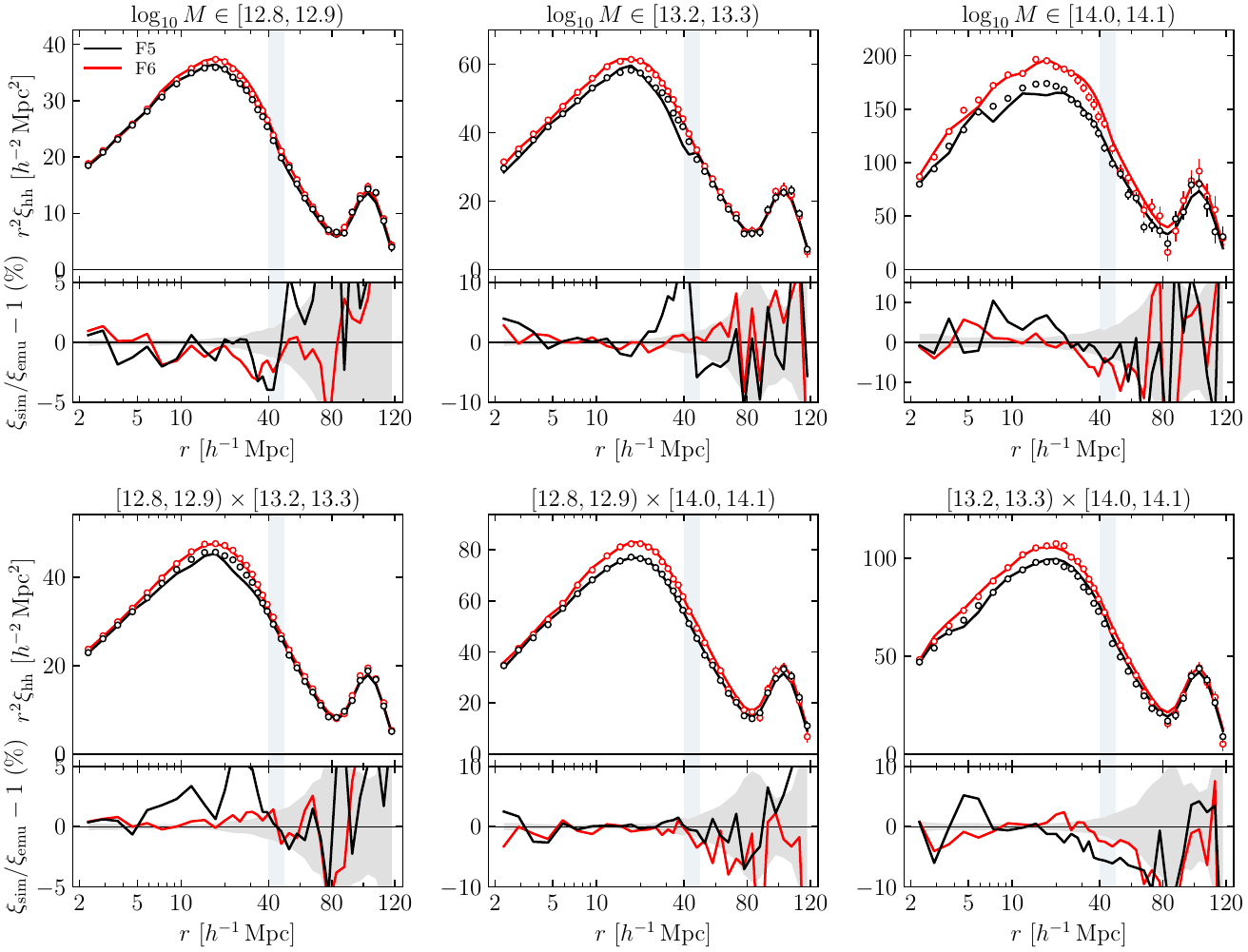}
  \caption{
  Halo correlation function in $0.1$-dex mass bins at $z=0.25$: the auto-correlations of three bins (top row) and their cross-correlations (bottom row) in the F5 (black) and F6 (red) fiducial suites. 
  Upper subpanels show $r^2\xhh$ for the mean of the independent realisations (6--100) of the simulations (points with error bars) and the emulator prediction converted from the samples of fixed number density (lines). 
  Lower subpanels show the fractional difference between them, with the error of the F5 mean as a grey band. 
  The $r$ axis and the vertical shaded strip are as in Fig.~\ref{fig:xihh-full}.~\plotscript{paper_figs/plot_xihh_massbin_pt.py}}
  \label{fig:xihh-massbin}
\end{figure*}

Fig.~\ref{fig:xihh-massbin} compares these predictions with $0.1$-dex bins measured from the independent realisations of the F5 and F6 suites.
Between $2$ and $50\Mpch$, after removing simulation sample noise following the method described in Appendix \ref{sec:noise}, the median error across pairs of bins below about $10^{13.6}\hMsun$ is $0.5\%$--$1\%$ in $\Lambda$CDM, $1\%$--$4\%$ in F5 and $1\%$--$2\%$ in F6.
For pairs with both bins above this mass, the median error is $2\%$--$7\%$ below $10\Mpch$.
Errors for individual pairs can be two to five times larger.

\section{Pairwise velocity moments}
\label{sec:vel}

The moments of the pairwise velocity of the halo samples of Section~\ref{sec:xihh-samples} are the third ingredient of the halo streaming model. 
They are presented in a companion paper (Paper~II). 
Paper~II emulates, for every pair of samples and in 59 separation bins from $0.5$ to $153.3\Mpch$, the mean radial pairwise velocity, the radial and transverse dispersions and the third (skewness) and fourth (kurtosis) moments, in $\Lambda$CDM and in $\fR$ gravity, from the simulations of Section~\ref{sec:sim} and with training data corrected for the shared initial phases (Appendix~\ref{sec:noise}). 
It also gives the halo model that turns these moments into those of galaxy pairs, with the offsets of the satellites from the centres of their host haloes in the two-halo term, and tests it on mock galaxy catalogues.

\section{Recovering $\fR$ gravity from mock galaxy clustering}
\label{sec:recovery}

As a first test of the emulators described above working together, we combine them with the emulator for pairwise-velocity moments (Paper~II) into the halo streaming model \citep{Ruan:2026MNRAS.553g1842R.HSM}, and check whether the resulting prediction of redshift-space galaxy clustering faithfully recovers the cosmology and gravity model of mock galaxy catalogues.

The mocks are built from the halo catalogues in the fiducial F5 and F6 suites, populated with a \acl{HOD} \citep[\acs{HOD};][]{Zheng:2007ApJ...667..760Z}\acused{HOD} model.
The data vector consists of the monopole and quadrupole of the redshift-space galaxy correlation function at $1$--$100\Mpch$, together with the galaxy number density. Their covariance is estimated from $\Lambda$CDM mocks of the \textsc{AbacusSummit} suite \mbox{\citep{Maksimova:2021MNRAS.508.4017M.ABACUSSUMMITOverview}}, rescaled to a volume of $8\,h^{-3}\,{\rm Gpc}^3$, comparable to that of one galaxy sample of a Stage-IV survey. We run Monte Carlo Markov chains to sample $\Omega_{\rm m0}$, $h$, $S_8$, $n_{\rm s}$, $\fRz$ and the four \ac{HOD} parameters with flat priors. No other part of the model is adjusted. As further tests, we fit three cosmologies of the training set.

\begin{figure*}
  \centering
  \includegraphics[width=0.47\textwidth]{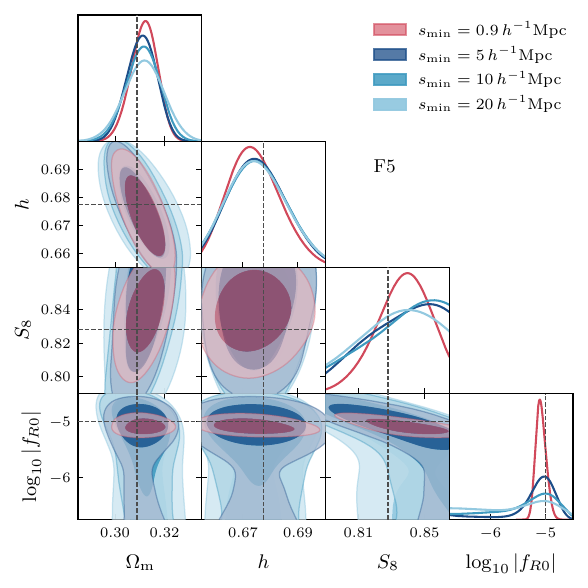}
  \hfill
  \includegraphics[width=0.47\textwidth]{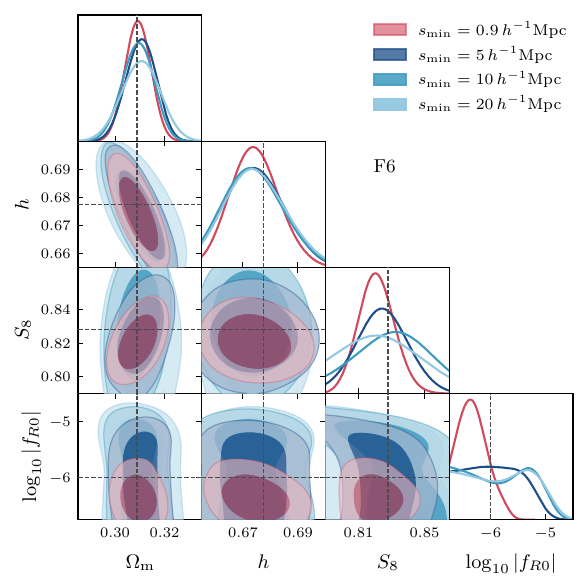}
  \caption{
  Posteriors of $\Omega_{\rm m0}$, $h$, $S_8$ and $\fRz$ from the redshift-space correlation-function multipoles of the F5 (left) and F6 (right) mock galaxies, with the errors of $8\Gpch$, for smallest separations of $0.9$ (red), $5$, $10$ and $20\Mpch$ (blue, from dark to light). 
  The other parameters are marginalised over. 
  Contours enclose $68\%$ and $95\%$ of accepted points. Dashed lines mark the true values.~\plotscript{paper_figs/fr_recovery/plot_smin_cosmo.py}}
  \label{fig:recovery-smin}
\end{figure*}

\begin{figure*}
  \centering
  \includegraphics[width=0.33\textwidth]{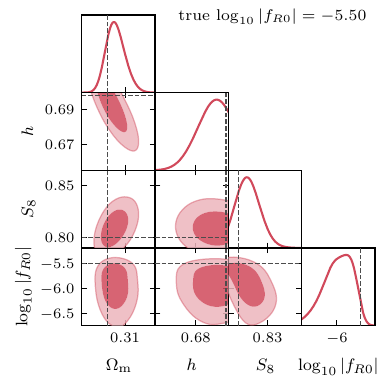}
  \includegraphics[width=0.33\textwidth]{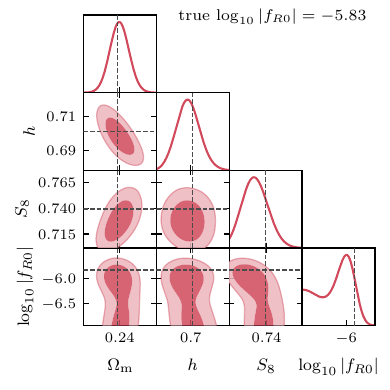}
  \includegraphics[width=0.33\textwidth]{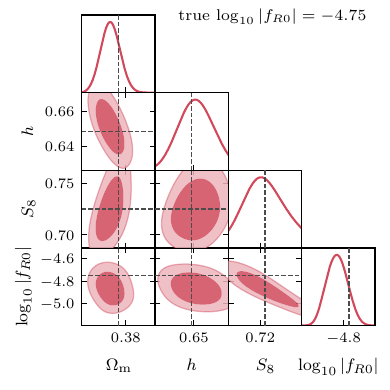}
  \caption{Posteriors of $\Omega_{\rm m0}$, $h$, $S_8$ and $\fRz$ for the three training set cosmologies used as truths, in the order of Table~\ref{tab:recovery} (true $\fRz=-5.50$, $-5.83$ and $-4.75$), from separations of $1$--$100\Mpch$ with the errors of $5.4\Gpch$. 
  The other parameters are marginalised over. 
  Contours enclose $68\%$ and $95\%$ of accepted points. Dashed lines mark the true values.~\plotscript{paper_figs/fr_recovery/plot_smin_cosmo.py}}
  \label{fig:recovery-design}
\end{figure*}

Table~\ref{tab:recovery} gives the recovered $\fRz$.
Using separations of $1$--$100\Mpch$, we recover $\fRz=-5.06\pm0.27$ for F5 and $-5.93\pm0.56$ for F6, and all the other eight parameters lie within $0.4$ half-widths of the $68\%$ interval from their true values (Fig.~\ref{fig:recovery-smin}). 
Most of the constraining power comes from small scales: removing the $r$ bins below $10$ or $20\Mpch$ widens the F5 posterior of $\fRz$ by factors of $2.1$ and $2.7$. 
Extending the data down to $0.9\Mpch$ narrows the posteriors by factors of $1.4$--$2.9$, though the truth of $\fRz$ now lies slightly outside $1\sigma$ for F6. We note that for real applications we are unlikely to go down to such small scales. 
The three training cosmologies are likewise recovered within their $68\%$ intervals (Fig.~\ref{fig:recovery-design}).

\begin{table}
\centering
\caption{Recovered $\fRz$ (median $\pm$ half the width of the $68\%$ interval) from the multipoles of mock galaxies between $s_{\min}$ and $100\Mpch$, for errors scaled to $8\Gpch$ (F5, F6) and $5.4\Gpch$ (training set cosmologies, for which only the smallest $s_{\min}$ is listed).}
\label{tab:recovery}
\setlength{\tabcolsep}{2pt}
{\footnotesize
\begin{tabular}{@{}lccccc@{}}
\toprule
 & true & \multicolumn{4}{c}{$s_{\min}\ [\Mpch]$} \\
target & $\fRz$ & $0.9$ & $5$ & $10$ & $20$ \\
\midrule
F5 & $-5.00$ & $-5.09{\pm}0.09$ & $-5.06{\pm}0.27$ & $-5.16{\pm}0.58$ &
$-5.39{\pm}0.72$ \\
F6 & $-6.00$ & $-6.33{\pm}0.27$ & $-5.93{\pm}0.56$ & $-5.78{\pm}0.66$ &
$-5.76{\pm}0.66$ \\
\midrule
model 2 & $-5.50$ & $-5.94{\pm}0.32$ & -- & -- & -- \\
model 36 & $-5.83$ & $-6.12{\pm}0.41$ & -- & -- & -- \\
model 3 & $-4.75$ & $-4.86{\pm}0.10$ & -- & -- & -- \\
\bottomrule
\end{tabular}}
\end{table}

\section{Discussion and conclusions}
\label{sec:conclusion}

We have presented \href{https://github.com/chzruan/freyja}{\textsc{haloemu}}, a set of Gaussian-process emulators of halo statistics in Hu--Sawicki $\fR$ gravity with $n=1$. They are trained on the \textsc{DEGRACE}-pilot simulations, in which every $\fR$ run is paired with a $\Lambda$CDM run of the same initial conditions, and they provide the modified-gravity ingredients of a halo streaming model of redshift-space galaxy clustering. The emulators described in this paper predict the halo mass function, matter power spectrum and halo correlation function; the pairwise-velocity moments of the same halo samples will be presented in Paper~II.

We find that the \ac{MG} signal is best emulated as a ratio to $\Lambda$CDM. 
Emulating the $\fR$ statistics directly over the five parameters plateaus at an error at few-percent level, because 64 cosmologies are too few to capture both the dependence on the background cosmology and the nonlinear response to $f_{R0}$. 
Emulating instead the boost with respect to the $\Lambda$CDM counterpart, in which the sample variance and the background dependences largely cancel, and multiplying it by the a $\Lambda$CDM emulator gives a leave-one-out accuracy of $0.4\%$--$0.6\%$ for the mass function and the matter power spectrum for interior cosmologies. 
It also reproduces the \ac{MG} response of the matter power spectrum in the fiducial suites to better than $0.1\%$.

For halo clustering, we use samples of fixed number density rather than fixed mass threshold, so that every cosmology has the same number of haloes in each of its 28 samples. 
Above $50\Mpch$, one-loop Lagrangian perturbation theory, computed for each cosmology with the scale-dependent linear growth of $\fR$ gravity, describes all auto- and cross-correlations with one linear bias per sample and one counterterm amplitude. 
The bias is emulated as a smooth correction to an analytic bias formula evaluated at the abundance-matched mass. 
Below $50\Mpch$, down to $0.5\Mpch$, we emulate the ratio of each measured correlation function to a reference built from the theory, fitted with a spline and compressed into 30 principal components. 
In $\fR$ gravity, both the bias and this small-scale ratio are emulated as boosts relative to their $\Lambda$CDM counterparts. 
Relative to the fiducial suites, the emulated bias is accurate to $0.4\%$--$1.0\%$, and the correlation function, for the median over pairs of samples at $2$--$10\Mpch$, to $0.3\%$ in $\Lambda$CDM and $0.8\%$--$1.0\%$ in $\fR$ gravity; beyond $\sim50\Mpch$ the accuracy is limited by the theory. 
The main limitations are the residual imprint of the shared \ac{IC}, which is smallest at the fiducial cosmologies, and the lower accuracy for sparse samples at small separations.

Used together in the halo streaming model, with the emulators for velocity moments presented in Paper~II, the emulators recover the strength of the scalar field from the redshift-space correlation function multipoles of mock galaxies (Section~\ref{sec:recovery}). 
With separations of $1$--$100\Mpch$ and errors appropriate to a volume of $8\,h^{-3}\,{\rm Gpc}^3$, we find $\fRz=-5.06\pm0.27$ for F5 and $-5.93\pm0.56$ for F6, with the other parameters within $0.4$ half-widths of their true values. 
Most of the information on the fifth force lies at small separations: extending the data down to $0.9\Mpch$ narrows the posterior of $\fRz$ by factors of $1.4$--$2.9$, but shifts it to $0.7$--$1.4$ half-widths below the true value, because the theory is $0.5\%$--$1\%$ too low below $2\Mpch$.
The next steps are to improve the theory on these scales and to test the pipeline on mocks that are independent of the emulators, including a $\Lambda$CDM one.

Finally, a training set that shares the random phases of initial conditions across cosmologies must be validated on independent realisations. 
Leave-one-out tests cannot detect a large-scale offset common to all training cosmologies, nor the part of it that survives the correction; the fiducial suites reveal both. 
We remove the common offset from the training data in two steps (Appendix~\ref{sec:noise}): a Zel'dovich correction on large scales, built from the \ac{IC} of each simulation, followed by one ratio per statistic and bin, calibrated on the independent $\Lambda$CDM realisations. 
The correction is tested on the F5 and F6 realisations that share the \ac{IC}s of the training set. 
The price is that the $\Lambda$CDM fiducial suite is no longer an independent test, and that a common error remains, which we report as a systematic error of the training set. 
In future simulation suites, varying the \ac{IC} from one cosmology to the next, while keeping them paired between the two gravity models, would turn this common offset into noise that averages down across the training cosmologies.

\section*{Acknowledgements}

C-ZR and BL are funded by the ERC Advanced Grant UNCA (UKRI Frontiers Research Guarantee No.~EP/Z533877/1). 
C-ZR thanks the Research Council of Norway for their support and the resources provided by UNINETT Sigma2 -- the National Infrastructure for High-Performance Computing and Data Storage in Norway.
This work used the DiRAC@Durham facility managed by the Institute for Computational Cosmology (ICC) on behalf of \href{https://www.dirac.ac.uk}{the UK STFC DiRAC HPC Facility}. This equipment was funded by BEIS capital funding via STFC capital grants ST/K00042X/1, ST/P002293/1, ST/R002371/1 and ST/S002502/1, Durham University and STFC operations grant ST/R000832/1. DiRAC is part of the National e-Infrastructure.

\section*{Data Availability}

The \href{https://github.com/chzruan/haloemu}{\textsc{haloemu}\,\faGithub} package, which contains the trained emulators presented in this work, is publicly available, together with its \href{https://chzruan.github.io/haloemu/}{documentation} and the scripts that reproduce the figures of this paper.
The GitHub icon at the end of each figure caption links to the script that produces that figure.
The \textsc{DEGRACE}-pilot simulation data will be shared on reasonable request to the corresponding author.

\bibliographystyle{mnras}
\bibliography{halostreaming}

\appendix

\section{Correcting for the shared initial phases}
\label{sec:noise}

As noted earlier, every training cosmology in both gravity theories is simulated using the same five sets of initial phases, each in a $1024\,h^{-1}\textrm{Mpc}$ box.
With only five realisations, the sample mean of a given statistic can depart noticeably from the ensemble average owing to \ac{SV}, and sharing the phases imprints the same large-scale offset across all training cosmologies.

We quantify this \ac{SV} offset using the fiducial $\Lambda$CDM cosmology, where realisations 6--100 provide 95 independent boxes.
At $z=0.25$, the mean of the five training realisations lies $3$--$4\%$ above the 95-box mean in the matter and halo correlation functions at $r \gtrsim 30\Mpch$, and $2.3\%$ above it in the halo mass function (cf. Fig.~\ref{fig:noise-f5}).
An emulator trained directly on these five realisations would inherit this bias at every cosmology, so we correct the training data before building the emulators.
Similar corrections have been applied to emulators built from fixed-phase suites \citep[e.g.][]{Wibking:2020MNRAS.492.2872W, Yuan:2022MNRAS.515..871Y, 2023A&A...672A..59R, Valogiannis:2024PhRvD.109j3503V, Burger:2024PhRvD.110h3517B,Xiao:2026arXiv260815083X}, all under the assumption that the fractional offset is independent of cosmology.
At the same time, pairing each $\fR$ simulation with a $\Lambda$CDM counterpart that shares the same \ac{IC}s remains an advantage when modelling the modified-gravity boost (Section~\ref{sec:boost}).

\subsection{The correction}
\label{subsec:method_correction}

Let $q$ be a statistic measured in one bin of a single simulation: the matter power spectrum $\pkmm(k)$, the pair density $1+\xi(r)$, a velocity moment, or the cumulative \ac{HMF} $n(>M)$.
In the fiducial $\Lambda$CDM suite, let $\bar q_{1-5}$ denote the mean of $q$ over realisations 1--5 (which share the initial phases of the training simulations), and $\bar q_{6-100}$ the mean over the 95 independent realisations.
Our correction combines two components: a scaling ratio measured from the fiducial suite and, wherever available, a control-variate term computed from the \ac{IC}s of each simulation and subtracted before the ratio is applied.

\textit{The ratio.} The simplest correction multiplies every training measurement by the ratio of the two fiducial means,
\begin{equation}
  q\;\to\;q\,\left[\frac{\bar q_{6-100}}{\bar q_{1-5}}
  \right]_{\textrm{fiducial~$\Lambda$CDM}}.
  \label{eq:fixed-ratio}
\end{equation}
This ratio is evaluated bin by bin in the fiducial suite and applied unchanged to every cosmology and both gravity models.
By construction, it shifts the mean of fiducial realisations 1--5 onto that of realisations 6--100.
At any other cosmology, however, this scaling is exact only if the five sets of phases shift $q$ by the same fraction as in the fiducial cosmology.
For $\pkmm$, this holds to within $0.2\%$ when averaged over broad $k$ bands up to $1\hMpc$.
It breaks down for the correlation functions at large separations: for $\xhh$ of the sample with $n=10^{-3}\,h^3\,{\rm Mpc}^{-3}$ at $30$--$40\Mpch$, the fiducial ratio changes $\xi$ by $3.0\%$, whereas the offset estimated for individual training cosmologies (using the method described next) differs from this by $0.9\%$ of $\xi$ (\ac{RMS}).

\textit{The Zel'dovich term.} On large scales, the offset of a simulation need not be inferred solely from the fiducial suite, because most of it is driven by the particular amplitudes and phases of its long-wavelength modes, which are known from its \ac{IC}s.
We exploit this via the method of control variates \citep{Kokron:2022JCAP...09..059K,DeRose:2023JCAP...02..008D}.
Suppose that for the same simulation we can compute a control quantity $c$ that (i) correlates with $q$ from realisation to realisation, and (ii) has an exactly known ensemble mean $\langle c\rangle$.
Then the shifted estimator
\begin{equation}
  q-t,\qquad t=\beta\,\big(c-\langle c\rangle\big),
  \label{eq:cv}
\end{equation}
has the same ensemble mean as $q$ for any constant $\beta$ (since $\langle t\rangle=0$), while reducing the variance for an appropriate choice of $\beta$ (this $\beta$ is unrelated to the bias parameters in Section~\ref{sec:xihh-model}).
The variance is minimised at $\beta={\rm Cov}(q,c)/{\rm Var}(c)$, where it is reduced by a factor of $1-\rho^2$, with $\rho$ being the correlation coefficient between $q$ and $c$.
Here, $c-\langle c\rangle$ measures how far the large-scale modes of a given realisation depart from the ensemble mean, and $\beta$ translates this into the corresponding shift in $q$.

We construct the control from the \ac{IC}s of each simulation in three steps.
First, we regenerate the linear density field up to $k\simeq1\hMpc$ from the simulation's white-noise field and linear power spectrum, scale it to the snapshot redshift using the $\Lambda$CDM linear growth factor, and smooth it with a Gaussian filter $\exp[-k^2/(2k_{\rm c}^2)]$ with $k_{\rm c}=0.4\hMpc$.
Second, we displace a uniform grid of $512^3$ particles using the Zel'dovich displacement of this smoothed field \citep{Zeldovich:1970A&A.....5...84Z}, $\bm{\Psi}(\bm{k})=i\bm{k}\,\delta_{\rm lin}(\bm{k})/k^2$.
Third, we measure the counterpart of $q$ from the displaced particles.
Its ensemble mean is the Zel'dovich prediction for the same smoothed linear power spectrum, computed without further approximation using \textsc{ZeNBu}\footnote{\url{https://github.com/sfschen/ZeNBu}} \citep{Kokron:2022JCAP...09..059K} and evaluated on the discrete Fourier modes of the simulation box.
Because each $\fR$ simulation shares the \ac{IC}s of its $\Lambda$CDM counterpart, we reuse the same Zel'dovich field for both; this introduces no bias, since property (ii) still holds, and at most slightly lowers $\rho$.

For the matter power spectrum, the control is the power spectrum $P_{\rm Z}(k)$ of the displaced particles measured in the same $k$ bins as $\pkmm$, giving
\begin{equation}
  t(k)=\beta(k)\,\big[P_{\rm Z}(k)-\langle P_{\rm Z}\rangle(k)\big].
  \label{eq:cv-matter}
\end{equation}
Here $\beta(k)$ is the slope of the linear regression of $\pkmm$ on $P_{\rm Z}$ across the fiducial realisations 6--100, evaluated bin by bin.
Averaged over the ranges $k<0.03$, $0.03$--$0.1$, $0.1$--$0.3$, and $0.3$--$1\hMpc$, we obtain $\beta=1.00$, $1.04$, $1.42$, and $4.68$, with $\rho^2=1.000$, $0.993$, $0.932$, and $0.756$.
Thus, the Zel'dovich field reproduces the simulation fluctuations almost exactly on linear scales, with the correlation gradually weakening towards smaller scales.
We compute this term up to $k=1\hMpc$.

For the halo correlation function, each grid particle is assigned the weight
\begin{equation}
  w_i(\bm{q})=1+b_{1,i}\,\delta(\bm{q})
  +b_{2,i}\,\big[\delta^2(\bm{q})-\langle\delta^2\rangle\big]
  +b_{s,i}\,\big[s^2(\bm{q})-\langle s^2\rangle\big],
  \label{eq:cv-weights}
\end{equation}
where $\delta(\bm{q})$ and $s^2(\bm{q})$ are the smoothed linear density and squared tidal field at the particle's initial position $\bm{q}$, so that the displaced particles form a model density field for halo sample $i$ \citep{Kokron:2022JCAP...09..059K}.
The three bias coefficients are fitted by least squares to the simulation halo density field, mode by mode at $k<0.1\hMpc$, jointly across the five realisations of each sample, cosmology, and gravity model.
For a pair of samples $(i,j)$, the control is the cross-spectrum $P_{{\rm Z},ij}(k)$ of their two model fields.
Since $\xi$ is the Fourier transform of the power spectrum, the control-variate term is given by a sum over the modes of the simulation box of volume $V$,
\begin{equation}
  t_{ij}(r)=\frac{1}{V}\sum_{\bm{k}}\beta_{ij}(k)\,
  \big[P_{{\rm Z},ij}(k)-\langle P_{{\rm Z},ij}\rangle(k)\big]\,
  \bar j_0(kr),
  \label{eq:cv-halo}
\end{equation}
where $\bar j_0(kr)$ is the spherical Bessel function $j_0$ averaged over the separation bin.
For $\beta_{ij}(k)$, we adopt the value that minimises the variance for Gaussian fields,
\begin{equation}
  \beta_{ij}=\frac{P_{{\rm h}_i{\rm Z}_j}\,P_{{\rm h}_j{\rm Z}_i}
  +P_{{\rm h}_i{\rm Z}_i}\,P_{{\rm h}_j{\rm Z}_j}}
  {P_{{\rm Z},ij}^2+P_{{\rm Z},ii}\,P_{{\rm Z},jj}},
  \label{eq:cv-beta}
\end{equation}
which reduces to $(P_{\rm hZ}/P_{\rm ZZ})^2$ for an auto-correlation.
Here $P_{{\rm h}_i{\rm Z}_j}$ is the cross-spectrum between halo sample $i$ and the model field of sample $j$, with all spectra averaged over the fiducial realisations 6--100.

Both $\beta(k)$ and $\beta_{ij}(k)$ are therefore calibrated on the fiducial suite and applied unchanged at all cosmologies.
Because $\langle t \rangle = 0$ for any choice of $\beta$, this cannot bias a training cosmology; a suboptimal $\beta$ at another cosmology merely leaves a slightly larger residual variance.

\textit{The combined correction.} The Zel'dovich term removes only the part of the offset tracked by the displaced linear field.
To account for the remaining non-linear offset, we subtract $t$ from every simulation (in both the training and fiducial suites) and apply the fiducial ratio to the residual,
\begin{equation}
  q\;\to\;(q-t)\,\left[\frac{\overline{(q-t)}_{6-100}}
  {\overline{(q-t)}_{1-5}}\right]_{\textrm{fiducial~$\Lambda$CDM}}.
  \label{eq:hybrid}
\end{equation}
Because the ratio now corrects only a small remainder, its cosmology dependence matters much less: in the $\xhh$ example above, the ratio shifts $\xi$ by $0.3\%$ rather than $3.0\%$.

We apply equation~(\ref{eq:hybrid}) wherever the Zel'dovich term is available and reduces the scatter: to $\pkmm$ at $k\le1\hMpc$, and to $\xhh$ beyond $30\Mpch$ for sample pairs in which both samples have $\log_{10}n\ge-4.2$.
We apply the ratio alone, equation~(\ref{eq:fixed-ratio}), to $\pkmm$ at $1<k\le6\hMpc$, to $\xhh$ of those same pairs between $2$ and $30\Mpch$ (taking the ratio of $\xi$ directly rather than $1+\xi$), to the \ac{HMF}, and to the velocity moments.
For the \ac{HMF}, a Zel'dovich control variate does not help because the scatter in halo counts above $10^{13}\hMsun$ is dominated by Poisson noise ($\rho^2=0.05$--$0.08$ with the variance of the regenerated linear field); for the velocity moments, a control variate was tested but not adopted.
For $\pkmm$ at $0.3<k\le1\hMpc$, we replace the numerator of equation~(\ref{eq:hybrid}) with the uncorrected mean $\bar q_{6-100}$, because over this range the Zel'dovich term averages to $0.1\%$ of $\pkmm$ rather than zero across the 95 fiducial realisations.

For pairs in which at least one sample is sparser than $\log_{10}n=-4.2$, the fiducial ratio measured from five realisations is dominated by shot noise and cannot be applied directly.
In these cases, we smooth the ratio over neighbouring number densities and damp it by raising it to a power $\lambda \in [0, 1]$, determined for each training cosmology by regressing the deviations of its five realisations from their mean against those of the phase-matched fiducial realisations.
In addition, the Zel'dovich term is subtracted with a weight that increases from zero at $5\Mpch$ to unity at $12\Mpch$.

\subsection{Corrected statistics}
\label{subsec:corrected_statistics}

We correct $\pkmm$ up to $k=6\hMpc$ and obtain $\xmm$ by Fourier transforming the corrected power spectrum.
For halo samples of fixed number density, we correct $\xhh\qty(r | n_1(>M_1), n_2(>M_2))$ from $2$ to $120.5\Mpch$ and the velocity moments from $2\Mpch$ out to their largest separation.
The \ac{HMF} $n(>M)$ is corrected below $10^{15.2}\hMsun$, above which realisations 1--5 contain fewer than 40 haloes.
We leave separations below $2\Mpch$ uncorrected, as halo exclusion dominates on these scales.
The velocity moments about zero, from which the third and fourth moments are emulated in the companion paper (Section~\ref{sec:vel}), are treated more conservatively: they are left uncorrected below $5\Mpch$, and the ratio of equation~(\ref{eq:fixed-ratio}) is tapered in between $5$ and $20\Mpch$, because applying the full ratio degraded emulator accuracy at small separations.

The correction is calibrated in $\Lambda$CDM and applied unchanged to $\fR$ gravity.
This is justified because each $\fR$ training simulation shares the \ac{IC}s of its $\Lambda$CDM counterpart, so a sample defined at fixed number density contains nearly the same haloes in both gravity models.
By contrast, haloes selected in a narrow mass bin differ between the two models due to mass shifts under modified gravity, so fixed mass bins are left uncorrected.

\begin{figure*}
  \includegraphics[width=\textwidth]{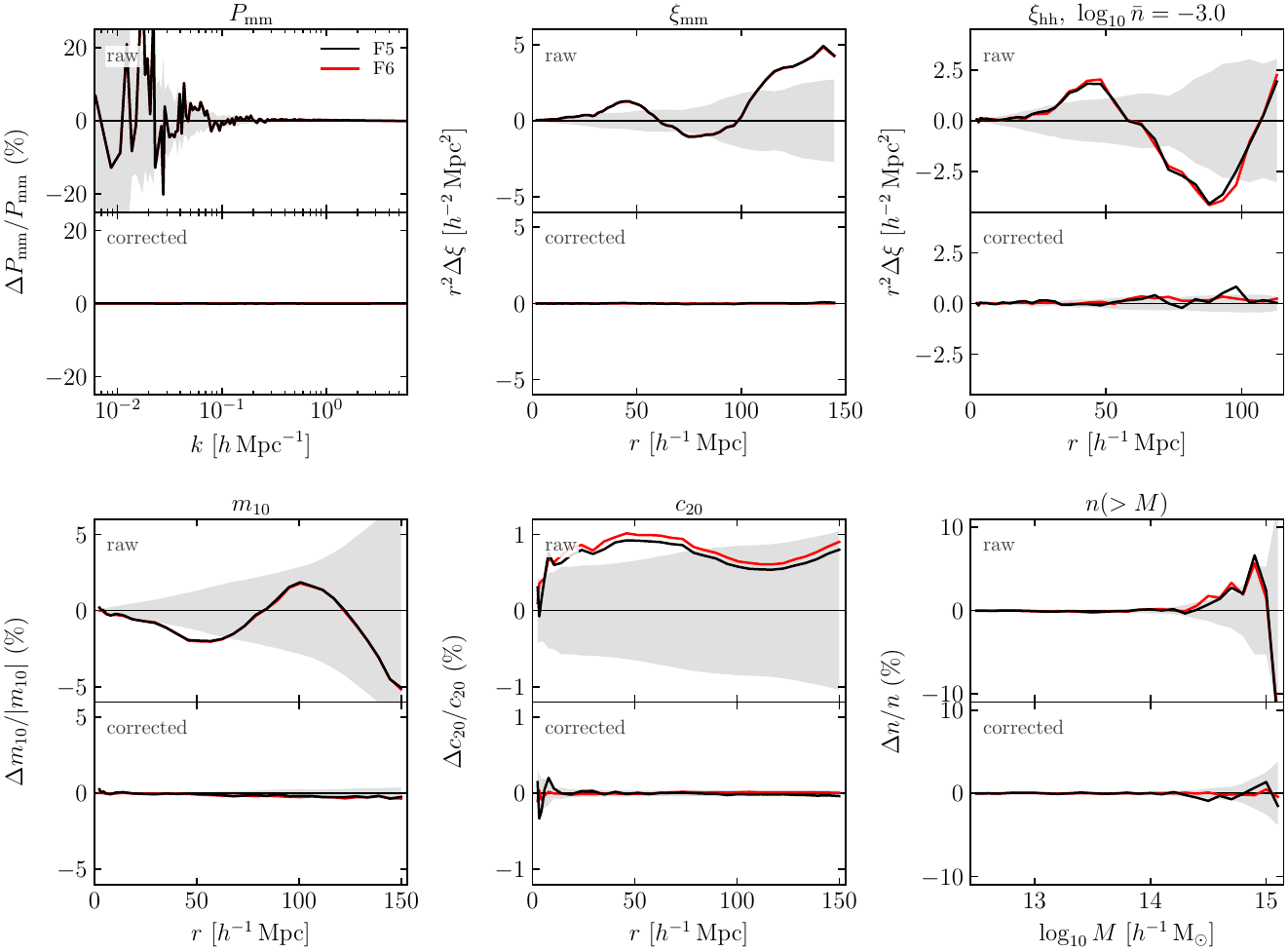}
  \caption{
  Test of the sample-variance correction on the fiducial $f(R)$ gravity suites F5 (black) and F6 (red) at $z=0.25$.
  For each statistic, the upper panel shows the fractional offset, $\bar{y}_{\text{5-box}} / \bar{y}_{\text{95-box}} - 1$, between the mean of realisations 1--5 (which share the initial conditions of the \textsc{degrace-pilot} training simulations) and the mean of realisations 6--100 in the same suite.
  The lower panel shows the residual after applying the correction derived from the fiducial $\Lambda$CDM suite.
  Grey shaded regions show the expected scatter of the uncorrected (upper) and corrected (lower) mean of five F5 realisations.~\plotscript{haloemu/campaigns/plot_noise_reduction_f5.py}
  }
  \label{fig:noise-f5}
\end{figure*}

\subsection{Test on the F5/F6 suites}
\label{subsec:test_correction}

By construction, the correction maps the mean of fiducial $\Lambda$CDM realisations 1--5 directly onto that of realisations 6--100, so it cannot be tested independently on the fiducial $\Lambda$CDM suite.
Instead, we apply the $\Lambda$CDM-derived correction to F5 and F6 realisations 1--5, which share the same \ac{IC}s but evolve under modified gravity, and compare the result with the mean of F5 and F6 realisations 6--100 (Fig.~\ref{fig:noise-f5}).
Whenever the Zel'dovich term is used, we also subtract it from the 95-realisation reference mean to remove the small large-scale fluctuation still present in a 95-box average.
For every statistic, the correction reduces the offset to a level consistent with the expected scatter of a corrected five-box mean (grey bands in the lower panels).

\label{lastpage}
\end{document}